\PassOptionsToPackage{hyperfootnotes=false}{hyperref}
\RequirePackage{float}
\documentclass[a4paper,fleqn]{cas-dc}
\usepackage[authoryear,sort]{natbib}
\usepackage{physics}
\usepackage[protrusion=false]{microtype}

\usepackage{booktabs}
\usepackage{pifont}
\usepackage{amssymb}
\usepackage{makecell}
\usepackage{mathtools}
\usepackage{amsthm}
\usepackage{algorithm}
\usepackage{algorithmic}

\usepackage{multirow}
\usepackage{graphicx}
\usepackage{threeparttable}

\usepackage[capitalize,noabbrev]{cleveref}
\graphicspath{{figures/}}

\theoremstyle{plain}

\theoremstyle{definition}

\theoremstyle{remark}

\usepackage{stfloats}
\usepackage[nospread,noshrink]{flushend}
\ExplSyntaxOn
\cs_set:Npn \__first_footerline: { }
\ExplSyntaxOff
\let\printorcid\relax
\makeatletter
\ExplSyntaxOn
\expandafter\patchcmd\csname environment~Abstract~code\endcsname
  {\hbox_to_wd:nn{\z@}{\box\g_stm_key_box}}
  {\hbox_overlap_right:n{\box\g_stm_key_box}}{}{\typeout{Abstract~patch~skipped}}
\ExplSyntaxOff
\makeatother
\hypersetup{hidelinks}
\begin{document}
\let\WriteBookmarks\relax
\shorttitle{Enhancing Data Re-uploading Quantum Classifiers}
\shortauthors{X. Yang et al.}

\title[mode=title]{Enhancing Data Re-uploading Quantum Classifiers through Fourier Coefficient Flexibility and Margin-Based Learning}

\author[1,2,3,4]{Xue Yang}
\author[1,2]{Rigui Zhou}
\cormark[1]
\author[3,5]{Dax Enshan Koh}
\cormark[1]
\author[4,6]{Siong Thye Goh}
\cormark[1]
\author[1]{Lai Wei}
\author[1,2]{ShiZheng Jia}
\author[3]{Young-Wook Cho}
\author[3]{Xuezhi Ma}
\author[7]{Hongyu Chen}

\stmaffsetup{size={\fontsize{7pt}{12pt}\selectfont},shape=\itshape,
  color=black,before=0pt,weight=\mdseries,align=\raggedright}
\ExplSyntaxOn
\cs_new_protected:Npn \paper_aff_line:n #1
  {
    \noindent
    \hbox_set:Nn \l_tmpa_box {#1}
    \dim_compare:nNnTF {\box_wd:N \l_tmpa_box} > {\linewidth}
      {\resizebox{\linewidth}{\height}{\box_use:N \l_tmpa_box}}
      {\box_use:N \l_tmpa_box}
    \par
  }
\cs_new_protected:Npn \paper_aff_render:
  {
    \group_begin:
    \l_stm_aff_setup_tl
    \l_stm_aff_align_tl \l_stm_aff_size_tl \l_stm_aff_shape_tl
    \seq_map_inline:cn {g_stm_aff\int_use:N \g_stm_aaugr_int _seq}
      {\paper_aff_line:n {##1}\vskip 2pt}
    \group_end:
  }
\cs_set_eq:NN \stmaddress \paper_aff_render:
\ExplSyntaxOff

\affiliation[1]{organization={School of Information Engineering, Shanghai Maritime University},
  city={Shanghai}, postcode={201306}, country={China}}
\affiliation[2]{organization={Research Center of Intelligent Information Processing and Quantum Intelligent Computing},
  city={Shanghai}, postcode={201306}, country={China}}
\affiliation[3]{organization={Quantum Innovation Centre (Q.InC), Agency for Science, Technology and Research (A*STAR)},
  addressline={2 Fusionopolis Way, Innovis \#08-03},
  city={Singapore}, postcode={138634}, country={Republic of Singapore}}
\affiliation[4]{organization={Institute of Advanced Intelligence and Computing (IAIC), Agency for Science, Technology and Research (A*STAR)},
  addressline={1 Fusionopolis Way, \#16-16 Connexis},
  city={Singapore}, postcode={138632}, country={Republic of Singapore}}
\affiliation[5]{organization={Engineering Cluster, Singapore Institute of Technology},
  addressline={1 Punggol Coast Road},
  city={Singapore}, postcode={828608}, country={Republic of Singapore}}
\affiliation[6]{organization={Lee Kong Chian School of Business, Singapore Management University (SMU)},
  city={Singapore}, postcode={178899}, country={Republic of Singapore}}
\affiliation[7]{organization={School of Computer Science and Technology, Tongji University},
  city={Shanghai}, postcode={201804}, country={China}}
\cortext[1]{Corresponding authors.}

\begin{abstract}
Data re-uploading enables parameterized quantum circuits (PQCs) to represent complex nonlinear functions with only a few qubits by repeatedly encoding input data. However, even when repeated encoding provides access to a rich set of Fourier frequencies, the variational circuit architecture may still constrain the tunability of the corresponding Fourier coefficients. For multiclass classification, it is equally important to translate the expressive power of quantum circuits into discriminative capability through an effective learning objective. To address these challenges, we propose FM-DRU, a data re-uploading quantum classification framework that integrates enhanced Fourier coefficient parameterization with measurement-based margin learning. First, we analyze the role of trainable rotation gates in parameterizing Fourier coefficients and design enhanced variational blocks to improve coefficient flexibility without expanding the accessible frequency set. Second, we construct class scores directly from computational-basis measurement probabilities and introduce a multiclass margin loss to widen the probability gap between the correct class and its strongest competitor. Our theoretical analysis further establishes a quantitative relationship between the classification margin in probability space and the distinguishability of quantum states belonging to different classes. Numerical experiments on MNIST and Fashion-MNIST demonstrate that both strategies independently improve classification performance, with further gains in accuracy achieved when combined. Using a single five-qubit circuit, FM-DRU achieves test accuracies of 95.20\% and 84.49\% on ten-class MNIST and Fashion-MNIST, respectively, attaining classification performance comparable to that of a classical multilayer perceptron with approximately ten times as many trainable parameters.
\end{abstract}

\maketitle
\hypersetup{pdfauthor={Xue Yang, Rigui Zhou, Dax Enshan Koh, Siong Thye Goh, Lai Wei, ShiZheng Jia, Young-Wook Cho, Xuezhi Ma, Hongyu Chen},
  pdfsubject={Quantum multiclass classification},
  pdfcreator={LaTeX with Elsevier cas-dc},
  pdfkeywords={Quantum machine learning, Parameterized quantum circuits, Variational quantum algorithm, Data re-uploading, Margin-based learning, Multiclass classification}}
\flushbottom
\advance\baselineskip by 0pt plus 0.65pt\relax
\setlength{\parskip}{0pt}
\newcommand{\fitheading}[2]{%
  \begingroup
  \sbox0{#2}%
  \ifdim\wd0>#1\relax
    \resizebox{#1}{\height}{#2}%
  \else\usebox0\fi
  \endgroup}
\newcommand{\compactsubsection}[1]{%
  \subsection[#1]{\fitheading{\dimexpr\columnwidth-22.2pt\relax}{#1}}}
\newcommand{\blockheading}[1]{\par\addvspace{4pt}\begingroup
  \raggedright\bfseries\noindent\fitheading{\columnwidth}{\fontsize{9.5}{11}\selectfont #1}\par\endgroup\nobreak\noindent\ignorespaces}
\emergencystretch=2em

\section{Introduction}

Identifying computational tasks for which quantum computers can outperform classical computers is a central goal of quantum information science. Quantum algorithms such as Shor's algorithm for integer factorization and the Harrow--Hassidim--Lloyd (HHL) algorithm for solving systems of linear equations offer potential computational advantages under specific conditions~\citep{shor1997polynomial,harrow2009quantum}. However, implementing these algorithms at scale relies on advances in fault-tolerant quantum computing~\citep{knill1998resilient,fowler2012surface,terhal2015quantum}. In the noisy intermediate-scale quantum (NISQ) era~\citep{preskill2018quantum,bharti2022noisy,cerezo2021variational}, variational quantum algorithms provide a promising approach to exploring practical computational tasks with limited quantum hardware resources~\citep{peruzzo2014variational,yang2025ihqgan,yang2026end,yang2026qfl,yang2026coqui}. In quantum machine learning, parameterized quantum circuits (PQCs) have been widely applied to classification tasks by learning input--output mappings through the optimization of trainable quantum gate parameters. Although hybrid quantum--classical models have demonstrated competitive performance in image classification, the inclusion of trainable classical components makes it difficult to independently assess the learning capabilities of quantum circuits~\citep{huang2026benchmark,yurtseven2026parallel,duong2026layer,rabby2026hyq,vamsi2026lean}. This motivates further investigation into how to fully exploit the learning capabilities of quantum circuits themselves.

Compared with binary classification, multiclass classification requires quantum classifiers to distinguish among multiple classes simultaneously, placing greater demands on their representational and discriminative capabilities. Various quantum circuit architectures have been explored, including quantum convolutional neural networks (QCNNs)~\citep{hur2022qcnn,feqcnn2026}, tensor network-based quantum classifiers~\citep{tnclassifier2022}, and data re-uploading quantum classifiers~\citep{perez2020reuploading,hamemb2025}. To perform multiclass classification, some studies have decomposed multiclass tasks into multiple binary classification subtasks or combined the outputs of multiple quantum circuits to generate final predictions~\citep{bai2024seqnn,distributedqnn2024,feng2027asdqcnn}. However, these approaches typically require training or evaluating multiple classifiers or circuits, introducing additional computational costs. Other studies have explored different quantum measurement and readout strategies to perform multiclass classification using a single quantum circuit~\citep{zeng2022multi,mordacci2024multi,san2026observable}, thereby reducing the reliance on multiple independent classifiers. As the number of classes increases, enhancing the expressive power of a single quantum circuit with a limited number of qubits and effectively exploiting measurement outcomes to distinguish among classes remain challenging.

Data re-uploading offers a promising approach to addressing this challenge. By repeatedly encoding input data between variational layers, data re-uploading parameterized quantum circuits (DRU-PQCs) can represent complex nonlinear functions using only a few qubits~\citep{perez2020reuploading,schuld2021encoding}. Previous studies have investigated the effects of data encoding strategies, the number of re-uploading layers, variational circuit depth, and quantum entanglement on classification performance~\citep{perez2020reuploading,hamemb2025}. In single-circuit multiclass classification, a classifier must learn a mapping from input data to quantum output states through trainable quantum operations and distinguish among classes based on measurement outcomes. The performance of data re-uploading quantum classifiers therefore depends on two closely related aspects: \textit{the range of input-dependent functions that the circuit can represent and how the learning objective guides the circuit toward measurement outcomes that effectively distinguish among classes.} From the perspective of function representation, Fourier analysis provides a mathematical framework for understanding the expressive power of data re-uploading quantum circuits. \citet{schuld2021encoding} showed that the measurement expectation value of a parameterized quantum circuit can be expressed as a finite Fourier series in the input data. The accessible frequency set is determined by the data encoding operations, whereas the corresponding Fourier coefficients depend on both the trainable quantum operations and the measurement observable. Increasing the number of data re-uploading layers can expand the accessible frequency set, enabling the circuit to represent more complex functions. However, access to a rich frequency set does not necessarily imply sufficient flexibility in controlling the contributions of individual frequency components. Constraints on Fourier coefficient parameterization may limit the ability of a quantum circuit to approximate a target function, even when all required frequencies are accessible. This raises the question of how to enhance Fourier coefficient flexibility through variational circuit design while keeping the data encoding architecture fixed. From the perspective of learning objectives, translating the representational capacity of quantum circuits into effective class discrimination requires an appropriate training objective. \citet{du2023power} highlighted the importance of training loss in quantum multiclass classification through an analysis of expected risk. Cross-entropy is widely used as a loss function in quantum classifiers~\citep{zeng2022multi,mordacci2024multi,san2026observable}. For quantum classifiers that directly use computational-basis measurement probabilities as class scores, these probabilities originate from the same quantum state and are subject to a common normalization constraint. With one-hot labels, minimizing binary cross-entropy (BCE) loss encourages the probability of the correct class to approach one and those of all competing classes to approach zero. Consequently, achieving zero loss requires the quantum output state to coincide with the computational basis state corresponding to the correct class, up to a global phase. However, correct multiclass classification only requires the probability of the correct class to exceed those of all competing classes. Exact target-state matching therefore imposes stronger constraints on the quantum output state than are necessary for correct classification.

Classification margins provide a natural way to relax these constraints. By quantifying the difference between the scores of the correct class and its strongest competitor, the classification margin directly characterizes the degree of separation between competing predictions. Recent studies have established margin-based generalization error bounds for quantum models and further investigated the effects of trainable encodings on their generalization ability~\citep{hur2025margins,ryu2026margin}. These studies reveal a connection between classification margins and the generalization properties of quantum models. For multiclass classification based on quantum measurement probabilities, incorporating classification margins directly into the training objective may relax the requirement for exact target-state matching while preserving the distinguishability of quantum output states from different classes. How to formulate such a learning objective and theoretically characterize its implications for quantum state distinguishability warrants further investigation.

\begingroup\emergencystretch=3em
Motivated by these considerations, we propose \textbf{FM-DRU}, a data re-uploading quantum classification framework that integrates enhanced Fourier coefficient parameterization with measurement-based margin learning. In terms of circuit design, we analyze the relationship between trainable rotation gates and Fourier coefficients and introduce repeated ROT--CNOT units within each variational block to enrich Fourier coefficient parameterization while preserving the candidate frequency set. In terms of objective design, we directly map computational basis states to class labels and introduce a multiclass margin loss that constrains the measurement probability gap between the correct class and its strongest competitor. We further establish a quantitative relationship between the classification margin in probability space and the distinguishability of quantum output states, as characterized by their trace distance. We conduct numerical experiments on MNIST and Fashion-MNIST to evaluate the effectiveness of the proposed framework.\par\endgroup

The main contributions of this work are summarized as follows:
\begin{enumerate}
\item \textbf{Theoretical analysis of Fourier coefficient parameterization.} We derive the relationship between Fourier coefficients and trainable rotation parameters in data re-uploading quantum circuits. We demonstrate how introducing additional trainable rotation gates can enhance Fourier coefficient flexibility without expanding the candidate frequency set and develop an enhanced variational block based on this analysis.
\item \begingroup\emergencystretch=2em\relax \textbf{Measurement-based multiclass margin learning.} We propose a multiclass margin loss that directly optimizes the probability gap between the correct class and its strongest competitor. We establish a quantitative relationship between classification margins and quantum state distinguishability by proving that the trace distance between the output states of two samples from different classes is at least the prescribed margin whenever both samples satisfy it.\par\endgroup
\item \textbf{Improved single-circuit quantum multiclass classification.} FM-DRU achieves higher classification accuracy than the evaluated single-circuit quantum baselines on four-, eight-, and nine-class classification tasks. Using a single five-qubit circuit, FM-DRU achieves test accuracies of 95.20\% and 84.49\% on ten-class MNIST and Fashion-MNIST, respectively.
\item \textbf{Competitive performance against a classical classifier.} FM-DRU achieves classification accuracy comparable to that of a classical multilayer perceptron (MLP) with approximately ten times as many trainable parameters, demonstrating the potential of single-circuit quantum classifiers for multiclass classification.
\end{enumerate}

\section{Related Work}
\label{sec:background}

\compactsubsection{Quantum Neural Networks for Image Classification}
\label{sec:qnn-image-classification}

Quantum neural networks (QNNs) have been widely investigated for image classification. Inspired by classical convolutional neural networks, \citet{hur2022qcnn} investigated quantum convolutional neural networks (QCNNs) for image classification and systematically evaluated the effects of different circuit architectures, data encoding methods, and classical preprocessing strategies on classification performance using the MNIST and Fashion-MNIST datasets. To reduce reliance on classical dimensionality reduction, \citet{feqcnn2026} proposed a quantum encoding scheme that encodes 16 pixels per qubit, enabling a QCNN to directly process full-resolution $28 \times 28$ MNIST images using 49 qubits. Multiclass classification strategies for QCNNs have also been explored. \citet{feng2027asdqcnn} extended the decreasing quantum convolutional neural network (DQCNN) from binary to multiclass classification using a one-versus-rest (OvR) strategy and further introduced an angle superposition mechanism to mitigate class imbalance, resulting in AS-DQCNN. Beyond QCNNs, tensor network architectures have also been applied to quantum image classification. \citet{tnclassifier2022} investigated multiclass quantum classifiers based on tree tensor networks (TTNs) and the multiscale entanglement renormalization ansatz (MERA) and evaluated their performance on MNIST image classification and quantum phase recognition tasks. In addition, QNNs based on data re-uploading offer an alternative approach to enhancing model expressivity with a limited number of qubits~\citep{perez2020reuploading,hamemb2025}. By repeatedly encoding input features across different layers of a quantum circuit, these models can represent more complex input-dependent functions.

\compactsubsection{Fourier Representation of Data Re-uploading Circuits}

\citet{perez2020reuploading} introduced a single-qubit data-re\-uploading classifier that encodes the same input multiple times to learn nonlinear decision boundaries. They discussed the classifier's universality by drawing on the universal approximation theorem for classical neural networks. \citet{hamemb2025} combined quantum Hamiltonian embedding with data re-uploading, using Hamiltonian evolution to repeatedly encode image data while preserving as much of the two-dimensional spatial structure of the images as possible. From a Fourier perspective, \citet{schuld2021encoding} explained how repeated encoding expands the set of candidate Fourier frequencies. Whether the circuit can use those frequencies to approximate a target function also depends on whether the trainable operations and measurement observable can realize the required Fourier coefficients. Their universality result allows the system size to grow and assumes that the trainable blocks can implement arbitrary global unitaries. For single-qubit circuits, P\'erez-Salinas et al.\ extended the earlier classifier analysis to function approximation, giving univariate and multivariate constructions based on Fourier series and the classical universal approximation theorem, respectively. Yu et al.\ examined the role of interleaved rotations under a fixed encoding. They constructed the rotation parameters layer by layer from the coefficients of a target polynomial, establishing univariate universality for fixed-encoding single-qubit reuploading circuits. In the multivariate setting, they showed that the achievable combinations of Fourier coefficients are constrained by the available parameter degrees of freedom even when the encoding generates a rich frequency set.

Subsequent work has examined gradients and constraints on Fourier coefficients. \citet{barthe2024gradients} showed that data reuploading does not necessarily increase the variance of parameter gradients. Although repeated encoding can raise the maximum accessible frequency, Fourier components near the edge of the spectrum typically contribute less to the output in the random circuits they studied. \citet{mhiri2025constrained} introduced frequency redundancy, the number of encoding combinations that generate a given frequency. In their random-circuit analysis, greater redundancy was associated with larger variance of the corresponding Fourier coefficients. Under certain conditions, the variance of some coefficients decays exponentially with the number of qubits, reducing the typical contribution of those frequencies. Thus, access to more frequencies alone does not guarantee better approximation of complex functions. \citet{strobl2026fingerprints} introduced Fourier fingerprints to characterize correlations among a circuit's Fourier coefficients. In their numerical experiments, circuits with lower average coefficient correlations generally achieved better fits on the tasks studied. \citet{sulimov2026hidden} identified further architectural constraints: circuit symmetries can force some coefficients to vanish, and particular encodings can bound coefficient magnitudes. These restrictions can limit the achievable approximation accuracy before training begins.

\subsection[Quantum Multiclass Classification and Learning Objectives]{\fitheading{\dimexpr\columnwidth-22.2pt\relax}{\fontsize{10.5}{12}\selectfont Quantum Multiclass Classification and Learning Objectives}}

\advance\baselineskip by 0pt plus 0.01pt\relax Existing parameterized quantum classifiers generally perform multiclass classification by combining multiple classifiers or by extracting class predictions from a single quantum circuit. For the former approach, \citet{silver2023quilt} proposed the QUILT framework, which combines quantum classifiers with different circuit architectures to distinguish among multiple classes. Another common strategy is to decompose a multiclass classification task into several binary classification subtasks and combine their predictions to determine the final class. \citet{roncallo2026divide} systematically compared different decomposition strategies in terms of classification performance and computational cost. \citet{tu2026papus} further adapted the complexity of data encoding circuits to the difficulty of individual binary classification subtasks. \citet{bai2024seqnn} proposed a superposition-enhanced quantum neural network (SEQNN) that combines quantum superposition with a one-vs-all classification strategy. \citet{feng2027asdqcnn} employed class-specific binary classifiers with a shared feature extraction backbone in DQCNN and AS-DQCNN. \citet{distributedqnn2024} proposed a distributed quantum neural network that partitions input features across multiple smaller quantum circuits and aggregates their expectation values to generate predictions. These approaches introduce additional computational costs associated with training or evaluating multiple classifiers or quantum circuits. The single-circuit approach aims to obtain predictions for multiple classes from the same quantum output state. \citet{perez2020reuploading} mapped different classes to distinct reference states on the Bloch sphere and classified inputs based on the fidelity between the output state and each reference state. Building on this approach, \citet{wu2023more} further considered correlations among classes and used quantum clustering to determine a label state for each class. They reconstructed the state of a single readout qubit from the expectation values of three observables and made predictions based on the distances between the reconstructed state and the label states. In addition to classification based on quantum label states, quantum measurement outcomes can also be used directly to construct classification features or class scores. \citet{zeng2022multi} extracted the expectation values of the three Pauli operators on all qubits and used a classical fully connected layer for multiclass classification. \citet{mordacci2024multi} directly mapped computational basis states to classes and used the measurement probabilities of four qubits to distinguish among ten classes. \citet{san2026observable} further compared measurement strategies based on Pauli strings and computational-basis projectors and examined the effects of the choice of observables on model trainability and classification performance.

Beyond circuit architectures and measurement strategies, the choice of learning objective also influences multiclass classification performance. \citet{du2023power} investigated the problem-dependent performance of quantum classifiers through an analysis of expected risk and identified training loss as a major factor determining classification performance in the settings studied. Cross-entropy is a commonly used loss function in quantum multiclass classification~\citep{zeng2022multi,mordacci2024multi,san2026observable}. Categorical cross-entropy primarily focuses on the predicted probability of the correct class~\citep{zhang2018generalized}, whereas margin-based learning explicitly optimizes the probability gap between the correct class and its strongest competitor~\citep{crammer2001algorithmic}. \citet{hur2025margins} established a generalization error bound for quantum models based on classification margins. \citet{ryu2026margin} extended this bound to quantum models with trainable encodings and quantified the effect of the additional complexity introduced by the encoding parameters on the generalization error bound. These studies have primarily investigated classification margins in relation to the generalization ability of quantum models. The relationship between classification margins defined through measurement probabilities and the distinguishability of quantum output states also merits investigation. Understanding this relationship can provide a theoretical foundation for incorporating classification margins directly into the training objectives of single-circuit quantum classifiers.

\section{Proposed Method}
\label{sec:method}

\subsection{Overview of FM-DRU}
\label{sec:fmdru-overview}

\begin{figure*}[pos=!t]
\centering
\includegraphics[width=\textwidth]{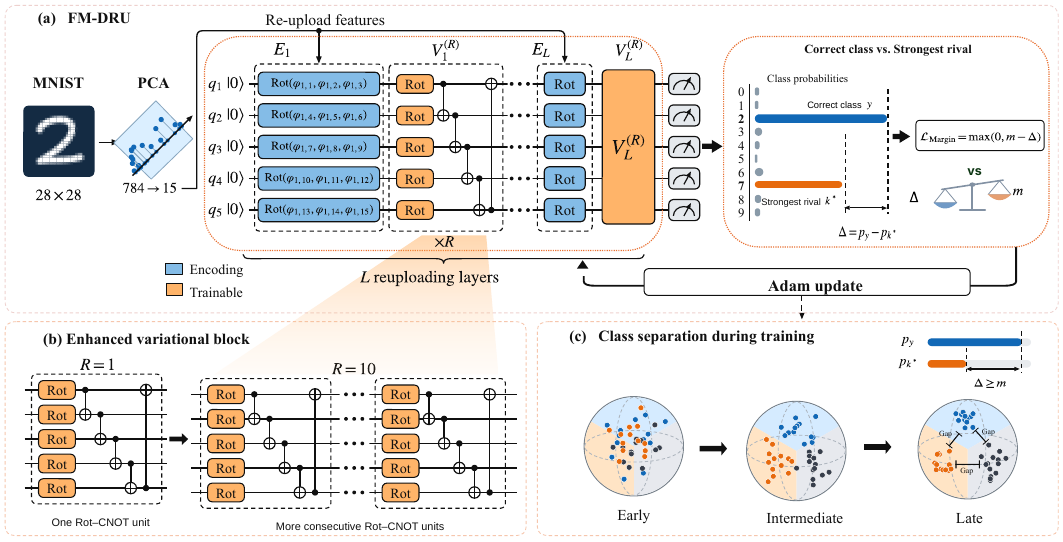}
\caption{\textbf{Overview of the proposed FM-DRU framework.} (a) Overall training pipeline. Image features extracted via PCA are repeatedly encoded into a quantum circuit, and computational-basis measurement probabilities are used as class scores. The circuit parameters are optimized using Adam to minimize the multiclass margin loss. (b) Enhanced variational block with repeated ROT--CNOT units to increase the flexibility of Fourier coefficient parameterization. (c) Schematic illustration of class separation during margin-based training. The margin loss encourages the probability gap $\Delta = p_y - p_{k^*}$ between the correct class $y$ and its strongest rival $k^*$ to reach or exceed a prescribed margin $m$.}
\label{fig:training-framework}
\end{figure*}

\begingroup\emergencystretch=2em\relax As illustrated in Fig.~\ref{fig:training-framework}(a), FM-DRU is a data re-uploading quantum classification framework that integrates enhanced Fourier coefficient parameterization with margin-based learning. First, principal component analysis (PCA) is applied to reduce the dimensionality of input images. The extracted features are then repeatedly encoded into a quantum circuit comprising $L$ data re-uploading layers. Each layer consists of a data encoding block $E_\ell$ and a variational block $V_\ell^{(R)}$, which perform feature encoding and trainable quantum state transformations, respectively.\par\endgroup

As shown in Fig.~\ref{fig:training-framework}(b), FM-DRU enhances the flexibility of Fourier coefficient parameterization by stacking $R$ consecutive ROT--CNOT units within each variational block. This design allows more trainable rotation parameters to participate in the construction of Fourier coefficients while preserving the candidate frequency set determined by the data encoding structure. The theoretical motivation and circuit design are presented in Section~\ref{sec:fmdru-fourier}.

At the circuit output, the measurement probabilities of selected computational basis states are directly used as class scores. FM-DRU employs a multiclass margin loss that encourages the probability gap between the correct class and its strongest rival to reach a prescribed margin $m$, thereby promoting class separation, as illustrated in Fig.~\ref{fig:training-framework}(c). The model parameters are iteratively updated using the Adam optimizer. The measurement-based margin learning mechanism and its theoretical analysis are presented in Section~\ref{sec:fmdru-margin}.

\compactsubsection{Enhanced Fourier Coefficient Parameterization}
\label{sec:fmdru-fourier}
\label{sec:fmdru-enhancement}

\blockheading{Fourier Representation of Data Re-uploading Circuits.}
Data re-uploading enables a model to represent more complex nonlinear functions by repeatedly encoding the input data in different layers of a quantum circuit. For a parameterized quantum circuit with $n$ qubits and $L$ data re-uploading layers, the unitary transformation is
\begin{equation}
\label{eq:fmdru-unitary}
U(\boldsymbol{x},\boldsymbol{\theta})
=V_L(\boldsymbol{\theta}_L)E_L(\boldsymbol{x})
\cdots V_1(\boldsymbol{\theta}_1)E_1(\boldsymbol{x}),
\end{equation}
where $E_\ell$ and $V_\ell$ denote the data encoding and variational operations in layer $\ell$, respectively, and $\boldsymbol{\theta}_\ell$ denotes the corresponding variational rotation parameters. We use affine angle encoding to map each input feature $x_j$ to a rotation angle $w_{\ell j}x_j+b_{\ell j}$, where $w_{\ell j}$ and $b_{\ell j}$ are the trainable encoding weight and bias, respectively.

Following the Fourier analysis of Schuld et al.~\citep{schuld2021encoding}, we spectrally decompose the encoding generators and group terms with the same input frequency to express the measurement expectation value as
\begin{equation}
\label{eq:fmdru-fourier-expansion}
f(\boldsymbol{x},\boldsymbol{\theta})
=\sum_{\boldsymbol{\omega}\in\Omega}
c_{\boldsymbol{\omega}}(\boldsymbol{\theta})
e^{i\boldsymbol{\omega}^{\top}\boldsymbol{x}},
\end{equation}
where $\Omega$ denotes the candidate frequency set and $c_{\boldsymbol{\omega}}(\boldsymbol{\theta})$ denotes the Fourier coefficient corresponding to frequency $\boldsymbol{\omega}$. According to Schuld et al.~\citep{schuld2021encoding}, the data encoding strategy determines the candidate frequency set, while the variational operations influence the corresponding Fourier coefficients.

\blockheading{Effect of Variational Depth on Fourier Coefficient Parameterization.}
Increasing the number of data uploads can expand the candidate frequency set. However, the ability of a model to represent complex functions also depends on how freely it can adjust the corresponding Fourier coefficients. We therefore examine the relationship between the variational rotation parameters and the Fourier coefficients.

Since data encoding gates and variational rotation gates have similar mathematical forms, the same spectral decomposition yields a finite Fourier expansion of the coefficients in Eq.~\eqref{eq:fmdru-fourier-expansion} with respect to the variational rotation parameters. Consider a variational circuit composed of $R_Y$ and $R_Z$ rotations and fixed entangling gates, with $P$ independent rotation parameters, each used exactly once. Then
\begin{equation}
\label{eq:fmdru-coefficient}
c_{\boldsymbol{\omega}}(\boldsymbol{\theta})
=\sum_{\boldsymbol m\in\{-1,0,1\}^{P}}
D_{\boldsymbol{\omega},\boldsymbol m}
e^{i(m_1\theta_1+\cdots+m_P\theta_P)}.
\end{equation}
Each $m_j\in\{-1,0,1\}$ is an eigenvalue difference of the rotation generator. These three values indicate that $\theta_j$ enters the exponent with a negative sign, is absent, or enters with a positive sign, respectively. Each $\boldsymbol m$ specifies a distinct combination of rotation parameters. The corresponding coefficient $D_{\boldsymbol{\omega},\boldsymbol m}\in\mathbb C$ depends on the circuit architecture, data encoding parameters, initial quantum state, and measurement observable, and is independent of $\boldsymbol{\theta}$. A detailed derivation of Eq.~\eqref{eq:fmdru-coefficient} is given in Appendix~\ref{app:fmdru-fourier}.

For $P=2$, examples of weighted terms in the expansion include
\[
D_{\boldsymbol{\omega},(1,0)}e^{i\theta_1},\;
D_{\boldsymbol{\omega},(1,1)}e^{i(\theta_1+\theta_2)},\;
D_{\boldsymbol{\omega},(1,-1)}e^{i(\theta_1-\theta_2)}
\]
These terms jointly determine the Fourier coefficient at frequency $\boldsymbol{\omega}$.

Since each $m_j$ in Eq.~\eqref{eq:fmdru-coefficient} takes one of three values, $P$ rotation parameters yield at most $3^P$ candidate terms. As the variational depth increases, more trainable rotation parameters can contribute to the Fourier coefficients in different combinations, allowing for a richer parameterization.

\blockheading{Variational Block Design with Repeated ROT--CNOT Units.}
Based on this analysis, we increase the depth of the variational blocks to enhance the tunability of the Fourier coefficients while keeping the encoding architecture fixed. Since consecutive ROT gates acting on the same qubit can be merged into a single ROT gate, we insert entangling operations between adjacent rotation layers. We repeat the resulting ROT--CNOT unit, consisting of a rotation layer and an entangling layer, $R$ times. We define the $\ell$th variational block as
\begin{equation}
\label{eq:fmdru-rot-block}
V_\ell^{(R)}(\boldsymbol{\theta}_\ell)
=CW_{\ell,R}\cdots CW_{\ell,1},
\end{equation}
where $C$ is a ring of CNOT gates applied sequentially in the order $1\to2,\ldots,(n-1)\to n,n\to1$. The $r$th trainable rotation layer in the $\ell$th variational block is
\begin{equation}
\label{eq:fmdru-rotation-layer}
W_{\ell,r}
=\bigotimes_{q=1}^{n}
\operatorname{Rot}(\boldsymbol{\theta}_{\ell,r,q}),
\end{equation}
where each single-qubit ROT gate is parameterized by three independent trainable rotation angles,
\begin{equation}
\label{eq:fmdru-rot-gate}
\operatorname{Rot}(\alpha,\beta,\gamma)
=R_Z(\gamma)R_Y(\beta)R_Z(\alpha).
\end{equation}

\compactsubsection{Measurement-Based Multiclass Margin Learning}
\label{sec:fmdru-margin}

\noindent\textbf{Measurement-Based Multiclass Prediction.}\quad
To exploit the probabilistic nature of quantum measurements, we assign each class a distinct computational basis state and use the measurement probabilities of a single quantum circuit for multiclass prediction. For a classification task with $K$ classes, we assign the first $K$ computational basis states of an $n$-qubit system to the classes, with $2\leq K\leq 2^n$. Let $\Theta$ denote all trainable parameters, including the encoding weights, encoding biases, and variational rotation angles. Given an input $\boldsymbol x$ and the initial state $|\psi_0\rangle=|0\rangle^{\otimes n}$, the Born rule gives the score for class $k$ as
\begin{equation}
\label{eq:margin-score}
p_k(\boldsymbol x;\Theta)
=|\langle k|U(\boldsymbol x;\Theta)|\psi_0\rangle|^2.
\end{equation}
All class scores are obtained by measuring the same circuit in the computational basis, without an additional trainable classical classification layer. We use the $K$ selected probabilities directly as scores without renormalizing them. Suppressing the arguments of $p_k$ for brevity, we predict
\begin{equation}
\label{eq:margin-prediction}
\hat y=\underset{0\leq k<K}{\arg\max}\;p_k.
\end{equation}

\noindent\textbf{Margin-Based Learning Objective.}\quad
By Eq.~\eqref{eq:margin-prediction}, the decision depends on the relative magnitudes of the class probabilities. A sample with true label $y$ is classified correctly whenever the probability of class $y$ exceeds that of its strongest competitor. We define the classification margin as the difference between these probabilities,
\begin{equation}
\label{eq:margin-gap}
\Delta(\boldsymbol x,y;\Theta)=p_y-\max_{k\neq y}p_k.
\end{equation}
Here and below, competing classes range over the other $K-1$ class labels. To encourage a sufficient probability gap between the correct class and its strongest competitor, we introduce a prescribed margin $m$ and define the multiclass margin loss as
\begin{equation}
\label{eq:margin-loss}
\mathcal L_{\mathrm{Margin}}
=\max\left(0,m-p_y+\max_{k\neq y}p_k\right).
\end{equation}
Since the largest possible probability gap is one, we choose $m\in(0,1)$. This choice requires a strictly positive gap without requiring the correct class to have probability one. When the classification margin falls below $m$, the loss penalizes the shortfall and encourages the model to widen the gap. Once the margin reaches or exceeds $m$, the loss for that sample is zero.

\blockheading{Theoretical Analysis of Measurement-Based Margin Learning.}
Different classification objectives impose different constraints on the output state of the quantum circuit. For a sample with true label $y$, the binary cross-entropy (BCE) loss with a one-hot target is
\begin{equation}
\label{eq:margin-bce}
\mathcal L_{\mathrm{BCE}}
=-\log p_y-\sum_{k\neq y}\log(1-p_k).
\end{equation}
Minimizing BCE drives the probability of the correct class toward one and those of all other classes toward zero. By Eq.~\eqref{eq:margin-score}, $p_y$ is also the squared overlap, or fidelity, between the output state and the target computational basis state $|y\rangle$. The ideal BCE objective thus maps all samples of a given class to the same target basis state.

The margin loss requires only that the correct class probability exceed that of the strongest competitor by at least $m$. The output state need not coincide with the target basis state. By Eqs.~\eqref{eq:margin-loss} and~\eqref{eq:margin-bce}, the sets of output states that yield zero loss are
\begin{equation}
\label{eq:margin-sets}
\begin{aligned}
\mathcal S_{\mathrm{BCE}}^{(y)}
&=\{|\psi\rangle:p_y=1\},\\[4pt]
\mathcal S_{\mathrm{Margin}}^{(y)}
&=\left\{|\psi\rangle:p_y-\max_{k\neq y}p_k\geq m\right\}.
\end{aligned}
\end{equation}
When $p_y=1$, all other computational basis states have zero probability. The classification margin is then one and necessarily meets the prescribed threshold. Even when $p_y<1$, the margin loss vanishes if the probability gap reaches $m$. For example, assign probability $(1+m)/2$ to the correct class, $(1-m)/2$ to one competing class, and zero to all remaining outcomes. The resulting classification margin is exactly $m$. Thus, for every $0<m<1$, in the space of all normalized output states,
\begin{equation}
\label{eq:margin-inclusion}
\mathcal S_{\mathrm{BCE}}^{(y)}
\subsetneq\mathcal S_{\mathrm{Margin}}^{(y)}.
\end{equation}
Equation~\eqref{eq:margin-inclusion} shows that margin learning allows a strictly larger set of quantum output states to attain zero loss than BCE. At zero BCE loss, samples from different classes correspond to mutually orthogonal computational basis states and are therefore perfectly distinguishable. Under margin learning, however, the separation between classes is specified through measurement probabilities. We therefore investigate how the prescribed classification margin in probability space constrains the distinguishability of the corresponding quantum output states. Consider two inputs $\boldsymbol x_a$ and $\boldsymbol x_b$ from distinct classes $a$ and $b$, respectively. Let $\rho_a$ and $\rho_b$ denote the density matrices of their output states. By the Born rule, the probabilities of observing the computational basis state $|k\rangle$ are
\[
\begin{aligned}
p_k(\boldsymbol x_a)&=\langle k|\rho_a|k\rangle,\\
p_k(\boldsymbol x_b)&=\langle k|\rho_b|k\rangle.
\end{aligned}
\]
Here, $p_k(\boldsymbol x_i)$ denotes the probability of outcome $k$ after the circuit processes input $\boldsymbol x_i$. The index $i\in\{a,b\}$ identifies the true class of the sample, and $k$ indexes the computational basis states. By Eq.~\eqref{eq:margin-loss}, if both samples meet the prescribed margin, the probability of the correct class exceeds that of the strongest competitor, and hence that of every competing class, by at least $m$. In particular, class $a$ leads class $b$ by at least $m$ for $\boldsymbol x_a$, and class $b$ leads class $a$ by at least $m$ for $\boldsymbol x_b$. Thus,
\begin{equation}
\label{eq:margin-pair}
\begin{aligned}
p_a(\boldsymbol x_a)-p_b(\boldsymbol x_a)&\geq m,\\
p_b(\boldsymbol x_b)-p_a(\boldsymbol x_b)&\geq m.
\end{aligned}
\end{equation}
We use the trace distance to quantify the distinguishability of the two output states. Equation~\eqref{eq:margin-pair} implies the lower bound
\begin{equation}
\label{eq:margin-trace}
D_{\mathrm{tr}}(\rho_a,\rho_b)
=\tfrac12\|\rho_a-\rho_b\|_1\geq m,
\end{equation}
where $\|\cdot\|_1$ denotes the trace norm. See \mbox{Appendix~\ref{app:margin}} for the proof. Equation~\eqref{eq:margin-trace} establishes a quantitative relationship between the classification margin in probability space and the distinguishability of quantum output states. Specifically, if two samples from different classes both satisfy the prescribed margin $m$, the trace distance between their output states is at least $m$. Thus, the classification margin provides a direct means of controlling the minimum distinguishability guaranteed between quantum output states of different classes.

\subsection{Training Algorithm}
\label{sec:fmdru-training}

FM-DRU combines the enhanced variational circuit architecture with measurement-based multiclass margin learning in an end-to-end training framework. We jointly optimize the encoding weights $\boldsymbol w$, encoding biases $\boldsymbol b$, and variational rotation parameters $\boldsymbol\theta$ by minimizing the multiclass margin loss.
Let $\mathcal D=\{(\boldsymbol x_i,y_i)\}_{i=1}^{N}$ be the training dataset, where $N$ is the number of training samples and $\boldsymbol x_i$ and $y_i$ denote the $i$th input and its class label, respectively. At the beginning of each epoch, we randomly shuffle $\mathcal D$ and divide it into mini-batches.
For each input, we initialize the quantum state to $|\psi_0\rangle=|0\rangle^{\otimes n}$ and apply $L$ data re-uploading layers in sequence. Each layer encodes the input features after a trainable affine transformation and then applies $R$ ROT--CNOT units. After the final layer, we obtain the class probabilities from Eq.~\eqref{eq:margin-score} and compute the loss for the sample using Eq.~\eqref{eq:margin-loss}.

For a mini-batch $\mathcal B\subseteq\mathcal D$ containing $|\mathcal B|$ samples, we average the individual losses to obtain the mini-batch loss used for the parameter update,
\begin{equation}
\label{eq:fmdru-batch}
\mathcal L_{\mathcal B}(\Theta)
=\frac{1}{|\mathcal B|}
\sum_{(\boldsymbol x_i,y_i)\in\mathcal B}
\mathcal L_{\mathrm{Margin}}(\boldsymbol x_i,y_i;\Theta),
\end{equation}
where $\mathcal L_{\mathrm{Margin}}(\boldsymbol x_i,y_i;\Theta)$ is the multiclass margin loss for a single sample defined in Eq.~\eqref{eq:margin-loss}.
During numerical simulation of the quantum circuit, we use reverse-mode automatic differentiation to compute the gradient of the mini-batch loss with respect to all trainable parameters $\Theta=(\boldsymbol w,\boldsymbol b,\boldsymbol\theta)$. After each mini-batch, Adam updates all three parameter groups jointly using this gradient. After training, we predict the class of each input using Eq.~\eqref{eq:margin-prediction}. Algorithm~\ref{alg:fmdru} summarizes the training procedure.

\setlength{\intextsep}{0pt}\par\medskip\begin{algorithm}[H]
\caption{Training Procedure of FM-DRU}
\label{alg:fmdru}
\renewcommand{\algorithmicrequire}{\textbf{Input:}}
\renewcommand{\algorithmicensure}{\textbf{Output:}}
\small\begin{algorithmic}[1]
\REQUIRE Training dataset $\mathcal D$, number of qubits $n$, number of classes $K$, number of data re-uploading layers $L$, number of ROT--CNOT repetitions $R$, margin $m$, batch size $B$, learning rate $\eta$, and number of epochs $T$.
\ENSURE Trained parameters $\Theta$.
\STATE Initialize $\Theta=(\boldsymbol w,\boldsymbol b,\boldsymbol\theta)$.
\STATE Initialize Adam with learning rate $\eta$.
\FOR{$t=1,\ldots,T$}
  \STATE Shuffle $\mathcal D$ and form mini-batches of size $B$.
  \FOR{each mini-batch $\mathcal B$}
    \FOR{each $(\boldsymbol x_i,y_i)\in\mathcal B$}
      \STATE $|\psi\rangle\gets |0\rangle^{\otimes n}$
      \FOR{$\ell=1,\ldots,L$}
        \STATE $\boldsymbol\phi_\ell\gets\boldsymbol w_\ell\odot\boldsymbol x_i+\boldsymbol b_\ell$
        \STATE $|\psi\rangle\gets E_\ell(\boldsymbol\phi_\ell)|\psi\rangle$
        \FOR{$r=1,\ldots,R$}
          \STATE $|\psi\rangle\gets W_{\ell,r}|\psi\rangle$
          \STATE $|\psi\rangle\gets C|\psi\rangle$
        \ENDFOR
      \ENDFOR
      \STATE $p_k\gets|\langle k|\psi\rangle|^2$, $k=0,\ldots,K-1$
      \STATE $\Delta_i\gets p_{y_i}-\max_{k\neq y_i}p_k$
      \STATE $\mathcal L_i\gets\max(0,m-\Delta_i)$
    \ENDFOR
    \STATE Compute $\mathcal L_{\mathcal B}(\Theta)$ using Eq.~\eqref{eq:fmdru-batch}.
    \STATE Compute $\nabla_\Theta\mathcal L_{\mathcal B}$ via reverse-mode automatic differentiation.
    \STATE Update $\Theta$ using Adam.
  \ENDFOR
\ENDFOR
\RETURN $\Theta$
\end{algorithmic}
\end{algorithm}
\setlength{\intextsep}{9pt plus 1pt minus 1pt}
\setlength{\dblfloatsep}{9pt plus 2pt minus 2pt}
\setlength{\dbltextfloatsep}{10pt plus 2pt minus 2pt}

\begingroup
\makeatletter
\let\CASdblfloat\@dblfloat
\def\@dblfloat#1{\CASdblfloat{#1}[!b]}
\makeatother
\begin{table*}[pos=!b]
\centering
\caption{Performance comparison of quantum classifiers
on binary classification tasks.}
\label{tab:binary_classification}
\begin{threeparttable}
\setlength{\tabcolsep}{5pt}
\renewcommand{\arraystretch}{0.9}
\setlength{\aboverulesep}{1pt}
\setlength{\belowrulesep}{1.5pt}
\setlength{\cmidrulesep}{1pt}
\footnotesize
\begin{tabular*}{0.90\textwidth}{@{\extracolsep{\fill}}lllrc}
\toprule
Dataset & Class labels & Method & Qubits & Test Acc. (\%) \\
\midrule

\multirow{13}{*}{MNIST}
& \multirow{5}{*}{0, 1}
& QCNN \citep{hur2022qcnn}
& 8 & $98.50 \pm 0.20$ \\

& & QCNN \citep{hur2022qcnn}
& 8 & $98.70 \pm 0.10$ \\

& & FE-QCNN \citep{feqcnn2026}
& 49 & $98.70 \pm 0.20$ \\

& & DQCNN \citep{feng2027asdqcnn}
& 8 & $99.18 \pm 0.42$ \\

& & FM-DRU (Ours)
& 5 & $\boldsymbol{99.93 \pm 0.05}$ \\

\cmidrule(lr){2-5}

& \multirow{2}{*}{2, 5} & DQCNN \citep{feng2027asdqcnn}
& 8 & 97.50\tnote{a} \\

& & FM-DRU (Ours)
& 5 & $\boldsymbol{98.96 \pm 0.31}$ \\

\cmidrule(lr){2-5}

& \multirow{2}{*}{3, 6} & DQCNN \citep{feng2027asdqcnn}
& 8 & 99.00\tnote{a} \\

& & FM-DRU (Ours)
& 5 & $\boldsymbol{99.92 \pm 0.03}$ \\

\cmidrule(lr){2-5}

& \multirow{2}{*}{4, 9}
& DQCNN \citep{feng2027asdqcnn}
& 8 & 93.00\tnote{a} \\

& & FM-DRU (Ours)
& 5 & $\boldsymbol{97.73 \pm 0.09}$ \\

\cmidrule(lr){2-5}

& \multirow{2}{*}{7, 8} & FE-QCNN \citep{feqcnn2026}
& 49 & 92.10\tnote{a} \\

& & FM-DRU (Ours)
& 5 & $\boldsymbol{99.06 \pm 0.20}$ \\

\midrule

\multirow{12}{*}{Fashion-MNIST}
& \multirow{4}{*}{0, 1}
& QCNN \citep{hur2022qcnn}
& 8 & $89.80 \pm 0.90$ \\

& & QCNN \citep{hur2022qcnn}
& 8 & $90.20 \pm 0.50$ \\

& & DQCNN \citep{feng2027asdqcnn}
& 8 & $95.00 \pm 0.32$ \\

& & FM-DRU (Ours)
& 5 & $\boldsymbol{98.87 \pm 0.07}$ \\

\cmidrule(lr){2-5}

& \multirow{2}{*}{2, 5} & DQCNN \citep{feng2027asdqcnn}
& 8 & 99.50\tnote{a} \\

& & FM-DRU (Ours)
& 5 & $\boldsymbol{99.91 \pm 0.06}$ \\

\cmidrule(lr){2-5}

& \multirow{2}{*}{2, 6}
& DQCNN \citep{feng2027asdqcnn}
& 8 & 80.00\tnote{a} \\

& & FM-DRU (Ours)
& 5 & $\boldsymbol{85.42 \pm 0.77}$ \\

\cmidrule(lr){2-5}

& \multirow{2}{*}{4, 7} & DQCNN \citep{feng2027asdqcnn}
& 8 & 97.50\tnote{a} \\

& & FM-DRU (Ours)
& 5 & $\boldsymbol{99.97 \pm 0.06}$ \\

\cmidrule(lr){2-5}

& \multirow{2}{*}{8, 9} & DQCNN \citep{feng2027asdqcnn}
& 8 & 99.50\tnote{a} \\

& & FM-DRU (Ours)
& 5 & $\boldsymbol{99.67 \pm 0.00}$ \\

\bottomrule
\end{tabular*}

\begin{tablenotes}[flushleft]
\footnotesize\raggedright
\item[a] SD not reported in~\citep{feng2027asdqcnn,feqcnn2026}.\quad Values are mean $\pm$ SD. Best results are in bold.
\end{tablenotes}
\end{threeparttable}
\end{table*}

\begin{table*}[pos=!b]
\centering
\caption{Performance comparison of single-circuit
quantum classifiers on multiclass classification tasks.}
\label{tab:single_circuit_multiclass}
\begin{threeparttable}
\setlength{\tabcolsep}{3pt}
\renewcommand{\arraystretch}{0.86}
\setlength{\aboverulesep}{1pt}
\setlength{\belowrulesep}{1pt}
\setlength{\cmidrulesep}{1pt}
\footnotesize
\begin{tabular*}{0.90\textwidth}{@{\extracolsep{\fill}}lllrc}
\toprule
Dataset & Class labels & Method
& Qubits & Test Acc. (\%) \\
\midrule

\multirow{7}{*}{MNIST}
& \multirow{4}{*}{0--3}
& TTN \citep{tnclassifier2022}
& 8 & $81.00 \pm 1.60$ \\

& & MERA \citep{tnclassifier2022}
& 8 & $85.00 \pm 1.90$ \\

& & FE-QCNN \citep{feqcnn2026}
& 49 & 55.10\tnote{a} \\

& & FM-DRU (Ours)
& 5 & $\boldsymbol{99.21 \pm 0.07}$ \\

\cmidrule(lr){2-5}

& \multirow{3}{*}{0--7}
& QCNN \citep{hamemb2025}
& 10 & 47.03\tnote{a} \\

& & HamEmb \citep{hamemb2025}
& 5 & 89.72\tnote{a} \\

& & FM-DRU (Ours)
& 5 & $\boldsymbol{97.30 \pm 0.10}$ \\

\midrule

\multirow{6}{*}{Fashion-MNIST}
& \multirow{4}{*}{0--7}
& QCNN \citep{hamemb2025}
& 10 & 42.90\tnote{a} \\

& & HamEmb \citep{hamemb2025}
& 5 & 77.77\tnote{a} \\

& & HamEmb (2\texttimes{} depth) \citep{hamemb2025}
& 5 & 79.61\tnote{a} \\

& & FM-DRU (Ours)
& 5 & $\boldsymbol{83.00 \pm 0.17}$ \\

\cmidrule(lr){2-5}

& \multirow{2}{*}{0--8}
& Du-QNN \citep{du2023power}
& 10 & $\approx 50.00$\tnote{b} \\

& & FM-DRU (Ours)
& 5 & $\boldsymbol{84.00 \pm 0.15}$ \\

\bottomrule
\end{tabular*}

\begin{tablenotes}[flushleft]
\footnotesize\raggedright
\item[a] SD not reported in~\citep{feqcnn2026,hamemb2025}.\quad\textsuperscript{b} Approximate accuracy~\citep{du2023power}.\quad Values are mean $\pm$ SD. Best results are in bold.
\end{tablenotes}
\end{threeparttable}
\end{table*}\endgroup

\section{Experiments}
\noindent\textbf{\textit{Datasets and Preprocessing.}}\quad
\label{Datasets and Evaluation Metric}%
We consider two publicly available datasets, MNIST and Fashion-MNIST. MNIST consists of handwritten digit images, while Fashion-MNIST contains images of various fashion items. Both datasets comprise ten classes of $28\times28$ grayscale images. To accommodate limited quantum resources, we apply principal component analysis (PCA) to reduce the original 784-dimensional image features to 15 dimensions and use the resulting features as inputs to the quantum circuit. To investigate the classification performance of FM-DRU across different numbers of classes, we construct classification tasks involving 2, 3, 4, 8, 9, and 10 classes.

\medskip
\begingroup\emergencystretch=3em
\noindent\textbf{\textit{Baselines and Evaluation Metrics.}}\quad
We evaluate FM-DRU against representative quantum and classical classifiers on MNIST and Fashion-MNIST. For binary classification, we consider QCNN~\citep{hur2022qcnn}, FE-QCNN~\citep{feqcnn2026}, and DQCNN~\citep{feng2027asdqcnn}. For single-circuit multiclass classification, we compare FM-DRU with TTN~\citep{tnclassifier2022}, MERA~\citep{tnclassifier2022}, FE-QCNN~\citep{feqcnn2026}, QCNN~\citep{hamemb2025}, HamEmb~\citep{hamemb2025}, and Du-QNN~\citep{du2023power}. For ten-class classification, we further include SEQNN~\citep{bai2024seqnn}, Distributed QNN~\citep{distributedqnn2024}, DQCNN~\citep{feng2027asdqcnn}, and AS-DQCNN~\citep{feng2027asdqcnn} to examine classification performance and quantum resource requirements. As a classical baseline, we use a multilayer perceptron (MLP) with two hidden layers of 256 and 128 neurons, respectively, both employing ReLU activations. The MLP takes the same 15-dimensional PCA features as FM-DRU and contains approximately ten times as many trainable parameters, enabling a comparison of classification performance and parameter efficiency.\par\endgroup

We assess classification performance primarily using test accuracy, defined as the fraction of test samples classified correctly. In the ablation study, we further evaluate macro-averaged precision, recall, and F1-score~\citep{opitz2024closer,opitz2019macro}. For each class, we compute precision and recall and calculate the F1-score as their harmonic mean. The macro-averaged metrics are obtained by taking the unweighted arithmetic mean of the corresponding class-wise scores, ensuring that each class contributes equally to the evaluation.

\medskip
\noindent\textbf{\textit{Implementation Details.}}\hspace{0.8em}
The experiments were conducted using JAX on an NVIDIA GeForce RTX 5090 GPU (32~GB). Gradients were computed via reverse-mode automatic differentiation. We trained each model for 1,000 epochs using the Adam optimizer ($\beta_1 = 0.9$, $\beta_2 = 0.999$) with a fixed learning rate of $10^{-3}$ and a mini-batch size of 256.

\section{Results}

\subsection{Comparison with Quantum Classifiers}
\label{sec:results-quantum}

\noindent\textbf{Binary Classification.}\quad
Table~\ref{tab:binary_classification} compares the performance of FM-DRU and existing quantum classifiers on binary classification tasks using MNIST and Fashion-MNIST. With only five qubits, FM-DRU achieved the highest reported test accuracy on all ten tasks, while the baselines required 8--49 qubits. On MNIST, test accuracy ranged from $97.73\%$ to $99.93\%$. The largest gain was on digits 7 and 8, where FM-DRU outperformed FE-QCNN by 6.96 percentage points. On Fashion-MNIST, FM-DRU achieved test accuracies above $98\%$ on four of the five tasks, reaching $99.97\%$ on classes 4 and 7. The largest gain on this dataset was on classes 2 and 6, where FM-DRU exceeded DQCNN by 5.42 percentage points. Overall, FM-DRU achieved higher reported binary classification accuracies with fewer qubits on both datasets.

\noindent\textbf{Single-Circuit Multiclass Classification.}\quad
Table~\ref{tab:single_circuit_multiclass} compares FM-DRU with existing single-circuit quantum classifiers on multiclass tasks using MNIST and Fashion-MNIST. With only five qubits, FM-DRU achieved the highest reported test accuracy on all four tasks. On MNIST, FM-DRU achieved mean test accuracies of $99.21\%$ and $97.30\%$ on the four-class and eight-class tasks, exceeding the best-performing baselines, MERA and HamEmb, by 14.21 and 7.58 percentage points, respectively. On Fashion-MNIST, FM-DRU achieved $83.00\%$ on the eight-class task and $84.00\%$ on the nine-class task. At the same five-qubit width, FM-DRU outperformed HamEmb on both eight-class tasks. Even when the depth of HamEmb was doubled on Fashion-MNIST, FM-DRU retained an advantage of 3.39 percentage points. These results show that FM-DRU can perform multiclass classification with a single five-qubit circuit, achieving higher reported test accuracies across all four tasks without increasing the qubit count.

\noindent\textbf{Ten-Class Classification and Quantum Resources.}\quad
Table~\ref{tab:ten_class_classification} compares the classification performance and quantum resource requirements of FM-DRU and existing quantum classifiers on ten-class MNIST and Fashion-MNIST. Among the methods compared, FM-DRU required the fewest qubits and circuits. It performed ten-class classification with a single five-qubit circuit, whereas the other methods used 7--10 qubits per circuit and 10--14 circuits or classifiers. On MNIST, FM-DRU achieved a mean test accuracy of $95.20\%$, exceeding SEQNN and DQCNN by 7.64 and 2.93 percentage points, respectively, and trailing the best-performing method, Distributed QNN, by only 0.94 percentage points. Notably, FM-DRU was the only method in this comparison to exceed $95\%$ accuracy on ten-class MNIST with a single quantum circuit. On Fashion-MNIST, FM-DRU achieved $84.49\%$, outperforming SEQNN by 15.17 percentage points but falling short of DQCNN and AS-DQCNN. Overall, FM-DRU performed ten-class classification with fewer qubits and circuits while maintaining competitive accuracy, particularly on MNIST.

\begin{table}[pos=!htbp]
\centering
\caption{Performance and resource comparison of quantum
classifiers on ten-class classification tasks.}
\label{tab:ten_class_classification}

\setlength{\tabcolsep}{1pt}
\renewcommand{\arraystretch}{0.92}
\setlength{\aboverulesep}{1pt}
\setlength{\belowrulesep}{1.5pt}
\setlength{\cmidrulesep}{1pt}
\footnotesize
\begin{tabular*}{\columnwidth}{@{\extracolsep{\fill}}l>{\raggedright\arraybackslash}p{67pt}rrc}
\toprule
Dataset & Method & Qubits & Circuits & Test Acc. (\%) \\
\midrule

\multirow{5}{*}{MNIST}
& SEQNN\textsuperscript{b}
& 8 & 10 & 87.56\textsuperscript{a} \\

& Distributed QNN\textsuperscript{c}
& 7 & 14 & \textbf{96.14}\textsuperscript{a} \\

& DQCNN\textsuperscript{d}
& 8 & 10 & $92.27 \pm 0.78$ \\

& AS-DQCNN\textsuperscript{d}
& 8 & 10 & $95.72 \pm 0.15$ \\

& FM-DRU (Ours)
& \textbf{5} & \textbf{1} & $95.20 \pm 0.08$ \\

\midrule

\multirow{4}{*}{\makecell[l]{Fashion-\\MNIST}}
& SEQNN\textsuperscript{b}
& 10 & 10 & 69.32\textsuperscript{a} \\

& DQCNN\textsuperscript{d}
& 8 & 10 & $88.28 \pm 0.17$ \\

& AS-DQCNN\textsuperscript{d}
& 8 & 10 & $\boldsymbol{95.52 \pm 0.15}$ \\

& FM-DRU (Ours)
& \textbf{5} & \textbf{1} & $84.49 \pm 0.22$ \\

\bottomrule
\end{tabular*}

\par\smallskip
\footnotesize\raggedright
\textsuperscript{a} SD not reported. Qubits are per circuit. Values are mean $\pm$ SD. Best results are in bold.\par
\textsuperscript{b}\citet{bai2024seqnn}. \textsuperscript{c}\citet{distributedqnn2024}. \textsuperscript{d}\citet{feng2027asdqcnn}.

\end{table}

\subsection{Comparison with Classical Neural Networks}
\label{sec:results-classical}
\setlength{\textfloatsep}{9pt plus 1pt minus 1pt}

\begin{figure*}[pos=!t]
\centering
\includegraphics[width=0.80\textwidth]{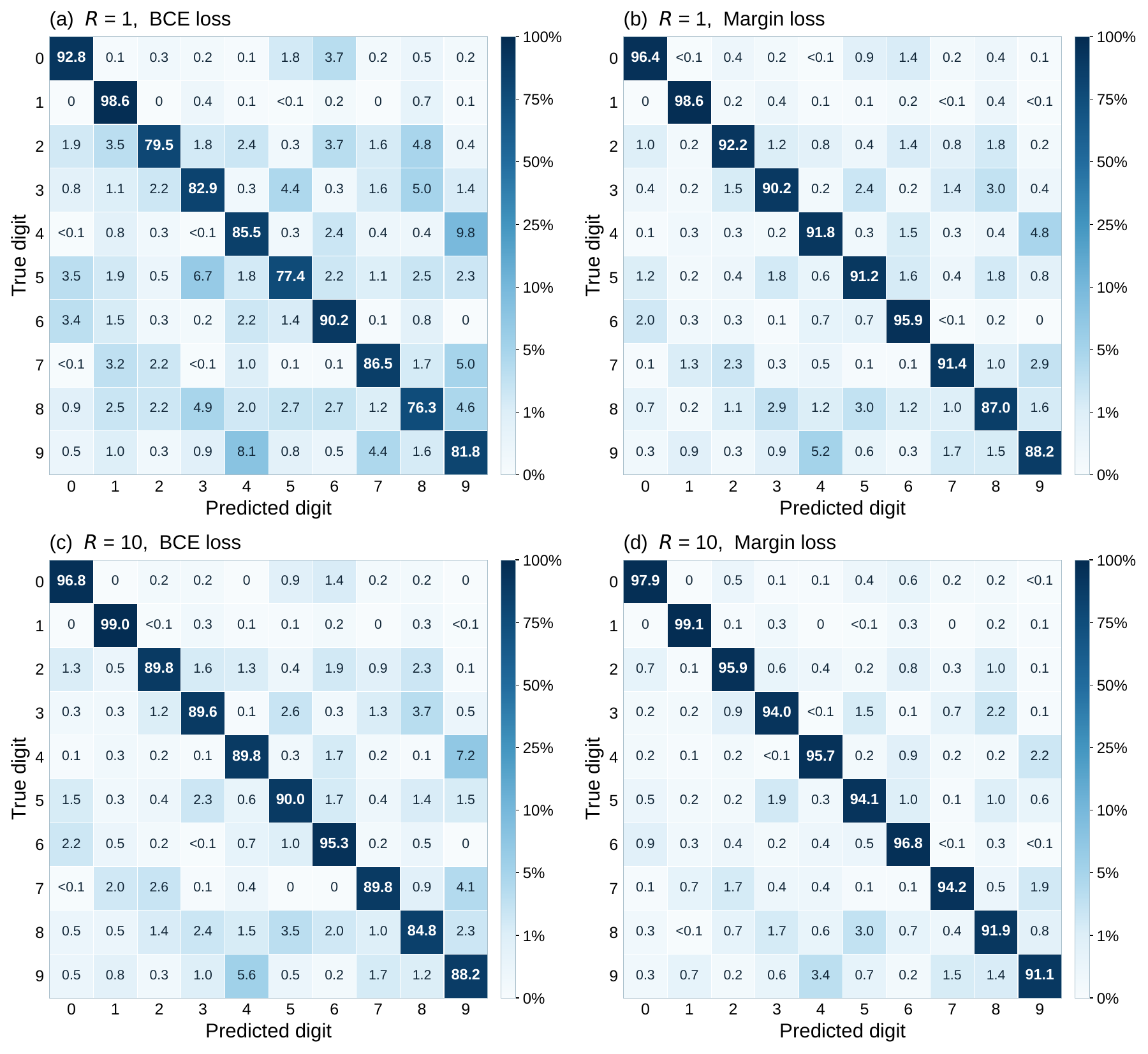}
\caption{Row-normalized confusion matrices for ten-class MNIST classification. The top row shows $R=1$ and the bottom row shows $R=10$, with BCE loss on the left and margin loss on the right. Each cell gives the percentage of samples of the true digit assigned to the predicted digit. Diagonal entries report per-class recall.}
\label{fig:mnist-confusion}
\end{figure*}
To assess whether a single quantum circuit with few qubits can match the classification accuracy of a classical neural network, we compare FM-DRU with the MLP on MNIST and Fashion-MNIST. As shown in Table~\ref{tab:classification_performance}, FM-DRU achieves classification accuracy comparable to that of the MLP across binary, three-class, and ten-class classification tasks using only a single five-qubit circuit.

\begin{table}[pos=!b]
\centering
\caption{Classification accuracy across datasets and tasks (\%).}
\label{tab:classification_performance}
\footnotesize
\renewcommand{\arraystretch}{1.09}
\setlength{\tabcolsep}{3pt}
\setlength{\aboverulesep}{1pt}
\setlength{\belowrulesep}{1.5pt}
\begin{tabular*}{\columnwidth}{@{}l@{\extracolsep{\fill}}ccc@{}}
\toprule
Dataset &
Classes &
FM-DRU &
MLP \\
\midrule

\multirow{5}{*}{MNIST}
& 0, 1    & $\boldsymbol{99.93 \pm 0.05}$ & $99.86 \pm 0.03$ \\
& 4, 9    & $97.73 \pm 0.09$ & $\boldsymbol{97.89 \pm 0.17}$ \\
& 0, 1, 2 & $\boldsymbol{99.51 \pm 0.08}$ & $99.35 \pm 0.08$ \\
& 3, 5, 8 & $96.24 \pm 0.13$ & $\boldsymbol{96.45 \pm 0.15}$ \\
& 0--9    & $95.20 \pm 0.08$ & $\boldsymbol{95.77 \pm 0.05}$ \\

\midrule
\multirow{5}{*}{\makecell[l]{Fashion-\\MNIST}}
& 0, 1    & $\boldsymbol{98.87 \pm 0.07}$ & $98.68 \pm 0.05$ \\
& 2, 4    & $84.57 \pm 0.71$ & $\boldsymbol{85.63 \pm 0.26}$ \\
& 1, 5, 8 & $\boldsymbol{99.61 \pm 0.03}$ & $99.47 \pm 0.09$ \\
& 0, 2, 4 & $87.59 \pm 0.17$ & $\boldsymbol{87.76 \pm 0.40}$ \\
& 0--9    & $\boldsymbol{84.49 \pm 0.22}$ & $84.45 \pm 0.27$ \\

\bottomrule
\end{tabular*}
\par\smallskip\noindent\begin{minipage}{\columnwidth}\raggedright\footnotesize
Values are mean $\pm$ SD. Best results are in bold.
\end{minipage}
\end{table}

\setlength{\dbltextfloatsep}{20pt plus 4pt minus 4pt}
\setlength{\intextsep}{9pt plus 1pt minus 1pt}
\subsection{Ablation Study of Model Components}
\label{sec:results-ablation}

To evaluate the individual and combined contributions of the enhanced variational block and margin-based learning, we conduct an ablation study on ten-class MNIST classification. The baseline block contains a single ROT--CNOT unit ($R=1$), and the enhanced block contains ten consecutive ROT--CNOT units ($R=10$). We train each configuration with either binary cross-entropy (BCE) loss or the proposed multiclass margin loss. We evaluate all four configurations using accuracy, macro-averaged precision, macro-averaged recall, and macro-averaged F1-score.

\begin{table}[pos=!htbp]
\centering
\caption{Ablation study on ten-class MNIST classification (\%).}
\label{tab:fmdru-ablation}
\footnotesize
\setlength{\tabcolsep}{0.85pt}
\renewcommand{\arraystretch}{1.22}
\begin{tabular*}{\columnwidth}{@{\extracolsep{\fill}}cccccc@{}}
\toprule
\makecell{Block\\Depth ($R$)} & Loss & Accuracy $\uparrow$ & Precision $\uparrow$ & Recall $\uparrow$ & F1-score $\uparrow$ \\
\midrule
1  & BCE    & $85.16\,{\pm}\,0.37$ & $85.26\,{\pm}\,0.39$ & $85.16\,{\pm}\,0.37$ & $85.07\,{\pm}\,0.38$ \\
10 & BCE    & $91.32\,{\pm}\,0.12$ & $91.35\,{\pm}\,0.11$ & $91.32\,{\pm}\,0.12$ & $91.30\,{\pm}\,0.12$ \\
1  & Margin & $92.29\,{\pm}\,0.09$ & $92.28\,{\pm}\,0.10$ & $92.29\,{\pm}\,0.09$ & $92.27\,{\pm}\,0.09$ \\
10 & Margin & $\boldsymbol{95.08\,{\pm}\,0.24}$ & $\boldsymbol{95.08\,{\pm}\,0.24}$ & $\boldsymbol{95.08\,{\pm}\,0.24}$ & $\boldsymbol{95.07\,{\pm}\,0.24}$ \\
\bottomrule
\end{tabular*}
\par\smallskip
\noindent\begin{minipage}{\linewidth}\raggedright\footnotesize
Values are mean $\pm$ SD. Best results are in bold.
\end{minipage}
\end{table}

Table~\ref{tab:fmdru-ablation} shows that increasing block depth and introducing margin loss each improve all four metrics. Under BCE loss, increasing $R$ from 1 to 10 raises mean test accuracy from $85.16\%$ to $91.32\%$. At $R=1$, replacing BCE with margin loss raises mean test accuracy to $92.29\%$. The shallow block trained with margin loss outperforms the deeper block trained with BCE loss on all four metrics. Combining both strategies yields the highest mean test accuracy of $95.08\%$, a gain of 9.92 percentage points over the baseline. The macro-averaged F1-score increases from $85.07\%$ to $95.07\%$. The confusion matrices in Fig.~\ref{fig:mnist-confusion} show how these gains vary by digit. At $R=1$, replacing BCE with margin loss increases recall for digits 2, 5, and 8 from $79.5\%$, $77.4\%$, and $76.3\%$ to $92.2\%$, $91.2\%$, and $87.0\%$, respectively. Combining margin loss with the enhanced block further reduces confusion between visually similar digits. Relative to the baseline, the proportion of 4s misclassified as 9s falls from $9.8\%$ to $2.2\%$, and the proportion of 9s misclassified as 4s falls from $8.1\%$ to $3.4\%$. With both strategies, recall exceeds $90\%$ for every digit, and the gap between the highest and lowest per-class recall narrows from 22.3 to 8.0 percentage points. These results show that FM-DRU distinguishes easily confused digits more reliably and achieves more uniform recall across classes.

\subsection{Effect of Variational Circuit Architecture}
\label{sec:results-architecture}

\begin{figure}[pos=!htbp,belowcap=0pt]
\centering
\includegraphics[width=0.99\columnwidth]{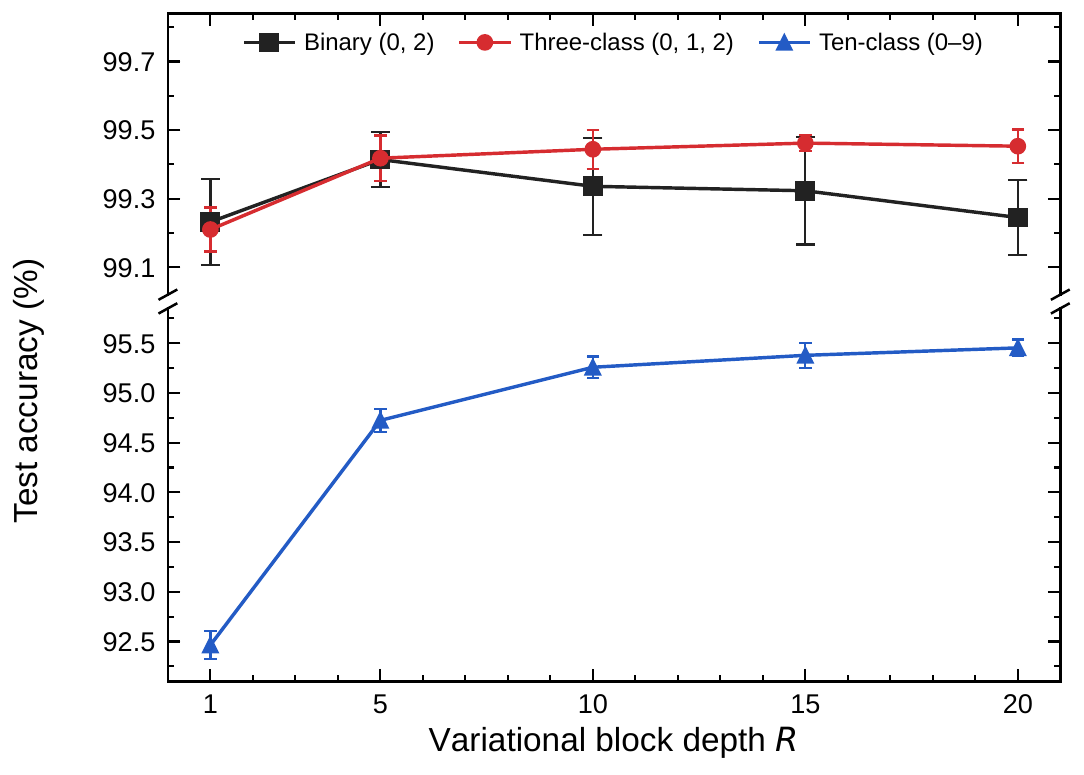}
\caption{Effect of variational block depth $R$ on FM-DRU test accuracy for binary, three-class, and ten-class MNIST classification. The vertical axis is broken to show both accuracy ranges. Error bars indicate the standard deviation across five independent runs. Shorter error bars indicate more consistent classification performance across runs.}
\label{fig:mnist-depth}
\end{figure}

\noindent\textbf{Variational Depth.}\quad
To investigate the effect of variational block depth on classification performance, we evaluate FM-DRU with $R\in\{1,5,10,15,20\}$ on binary, three-class, and ten-class MNIST classification tasks. As shown in Fig.~\ref{fig:mnist-depth}, the effect of variational depth varies across classification tasks. For binary and three-class classification, FM-DRU achieves accuracies above $99\%$ even with a single-layer variational block. Increasing $R$ from 1 to 5 improves the accuracy of both tasks. Beyond $R=5$, however, the mean accuracy gradually decreases for binary classification and remains relatively stable for three-class classification. These observations suggest that relatively shallow variational blocks may already provide sufficient representational capacity to distinguish the selected classes, and that further increases in circuit complexity do not necessarily improve classification performance. In contrast, ten-class classification exhibits a stronger dependence on variational depth. The accuracy increases from $92.46\%$ at $R=1$ to $95.26\%$ at $R=10$, corresponding to an improvement of 2.80 percentage points. The additional parameterized rotations and entangling operations introduced by deeper variational blocks may enhance the model's ability to capture more complex inter-class variations and learn more discriminative decision boundaries. However, doubling the variational block depth from $R=10$ to $R=20$ yields an additional improvement of only approximately 0.20 percentage points. Given these diminishing returns and the additional quantum gate overhead associated with deeper circuits, we adopt $R=10$ as the default configuration to balance classification performance and circuit complexity.

\begin{figure}[pos=!htbp]
\centering
\includegraphics[width=0.93\columnwidth]{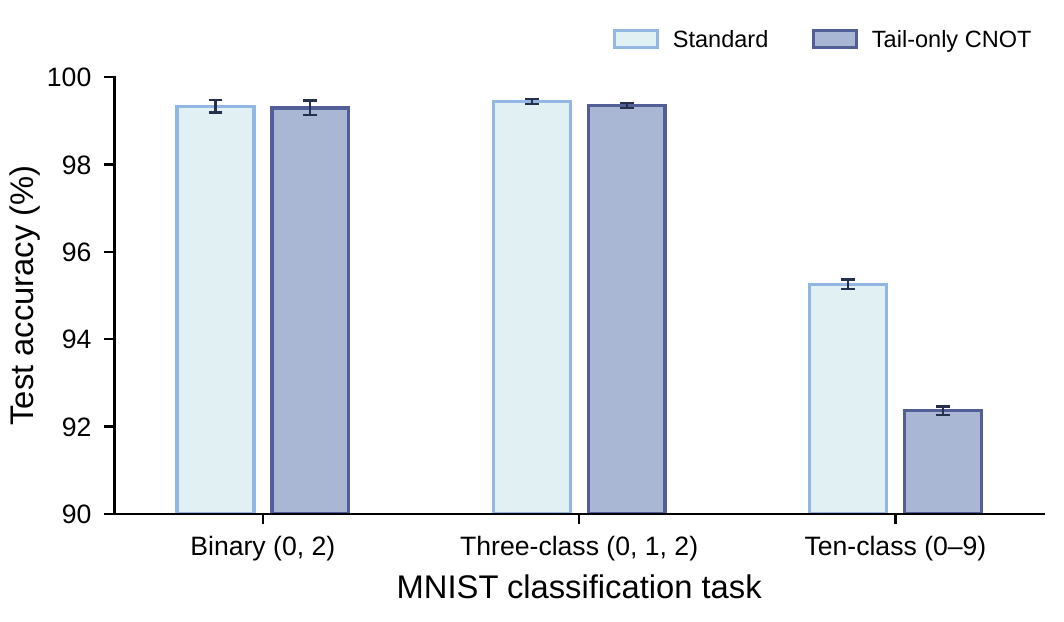}
\caption{Effect of intra-block entanglement on FM-DRU test accuracy for binary, three-class, and ten-class MNIST classification. Error bars indicate standard deviations.}
\label{fig:mnist-entanglement}
\end{figure}

\noindent\textbf{Intra-block Entanglement.}\quad
To investigate the effect of intra-block entanglement on classification performance, we compare two variational block designs with the same number of rotation layers. Standard FM-DRU (Standard) applies a CNOT entangling layer after each parameterized rotation layer, whereas the Tail-only CNOT variant applies a single CNOT entangling layer after the final rotation layer of each variational block. As shown in Fig.~\ref{fig:mnist-entanglement}, removing the entangling operations between adjacent rotation layers leads to a slight decrease in test accuracy for both binary and three-class classification, with accuracy remaining above $99\%$ in both cases. A more pronounced decrease is observed in ten-class classification, where test accuracy drops from $95.26\%$ to $92.37\%$. These results suggest that, among the MNIST tasks evaluated, intra-block entanglement contributes more to classification accuracy on the ten-class task than on the binary and three-class tasks. This may be because, without intervening entangling operations, consecutive rotations on the same qubit reduce to a single effective rotation, limiting the additional flexibility in tuning the Fourier coefficients provided by greater variational depth.

\begin{figure*}[pos=!t]
\centering
\includegraphics[width=0.91\textwidth]{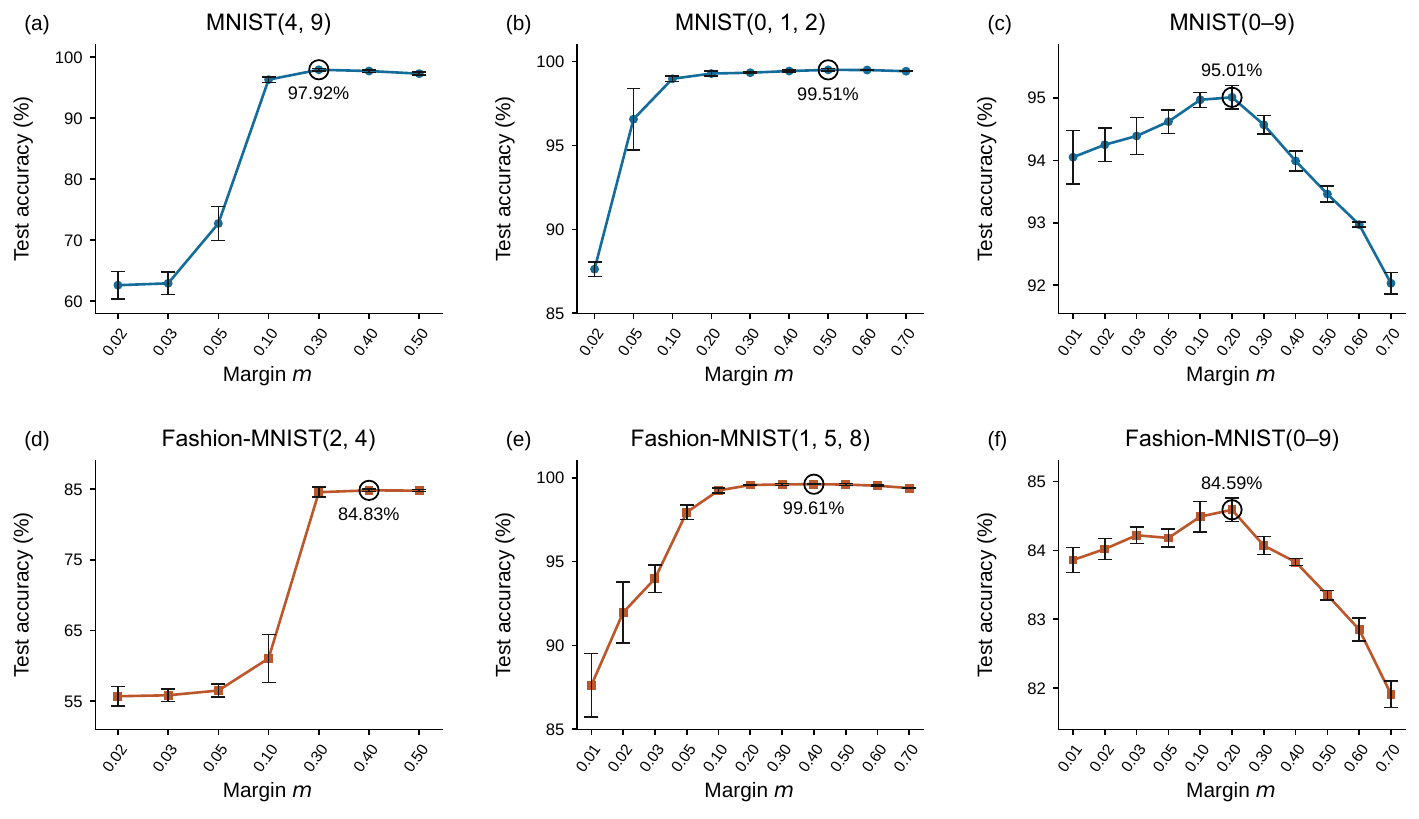}
\caption{\textbf{Effect of the classification margin $\boldsymbol{m}$ on FM-DRU performance.} (a)--(c) Binary (4, 9), three-class (0, 1, 2), and ten-class (0--9) classification on MNIST. (d)--(f) Binary (2, 4), three-class (1, 5, 8), and ten-class (0--9) classification on Fashion-MNIST. Error bars represent standard deviations across independent runs. Black circles indicate the highest mean test accuracy in each task.}
\label{fig:classification-margin}
\end{figure*}

\subsection{Effect of the Classification Margin}
\label{sec:results-margin}

To investigate the sensitivity of FM-DRU to the classification margin, we evaluate its performance under different values of $m$ on binary, three-class, and ten-class classification tasks across MNIST and Fashion-MNIST. As shown in Fig.~\ref{fig:classification-margin}, the effect of the margin exhibits similar trends across the two datasets for corresponding classification tasks.

For binary classification, a small margin leads to relatively low classification accuracy. Increasing $m$ substantially improves performance, with the highest accuracies of $97.92\%$ and $84.83\%$ achieved at $m=0.30$ and $m=0.40$ on MNIST and Fashion-MNIST, respectively. For three-class classification, accuracy initially increases with the margin and subsequently stabilizes, remaining above $99\%$ across both datasets for all evaluated margins from 0.20 to 0.70. In contrast, ten-class classification exhibits a more pronounced decline in accuracy at larger margins. Both datasets achieve their highest mean accuracies at $m=0.20$, reaching $95.01\%$ on MNIST and $84.59\%$ on Fashion-MNIST. This may be because an excessively small margin provides insufficient incentive to separate competing class scores, whereas an excessively large margin imposes overly restrictive constraints on probability-based class scores, particularly when more classes are involved. These results highlight the importance of selecting an appropriate classification margin for different classification tasks.

\section{Conclusion and Discussion}
\label{Conclusion}
\begingroup\emergencystretch=2em

\advance\baselineskip by 0pt plus 0.01pt\relax In this work, we proposed FM-DRU, a data re-uploading quantum classification framework that integrates enhanced Fourier coefficient parameterization with measurement-based margin learning. Our Fourier analysis shows that increasing the number of trainable rotation parameters can enrich the parameterization of Fourier coefficients without expanding the accessible frequency set. Based on this observation, we designed variational blocks with repeated rotation and entangling layers to enhance Fourier coefficient flexibility. Furthermore, we introduced a multiclass margin loss that directly exploits computational-basis measurement probabilities to encourage separation between the correct class and its strongest competitor. We further established a quantitative relationship between classification margins and quantum state distinguishability, providing a theoretical basis for measurement-based margin learning in quantum multiclass classification. Numerical experiments on MNIST and Fashion-MNIST demonstrated the effectiveness of FM-DRU across classification tasks with varying numbers of classes. Using a single five-qubit circuit, FM-DRU achieved ten-class classification accuracies of 95.20\% and 84.49\% on MNIST and Fashion-MNIST, respectively, comparable to those of the MLP. Among the single-circuit quantum classifiers compared in Table~\ref{tab:single_circuit_multiclass}, FM-DRU achieved the highest accuracy on all evaluated multiclass tasks. Ablation experiments on ten-class MNIST showed that enhanced variational blocks and margin-based learning independently improved classification accuracy from 85.16\% to 91.32\% and 92.29\%, respectively. Combining both strategies further increased the accuracy to 95.08\%.

Our findings provide several insights into the design of data re-uploading quantum classifiers. First, enhancing the parameterization of existing Fourier coefficients offers an effective way to improve classification performance without introducing additional data encoding layers. The benefits of increased variational depth and intra-block entanglement were particularly pronounced in ten-class classification, whereas relatively shallow variational blocks were sufficient for the evaluated binary and three-class tasks. The diminishing accuracy gains at greater depths further highlight the importance of balancing classification performance and circuit complexity. Second, the margin sensitivity analysis indicates that the appropriate degree of probability separation varies across classification tasks. In particular, excessively large margins degraded ten-class classification performance on both datasets, suggesting that overly restrictive separation requirements may limit the flexibility of probability-based multiclass learning. These findings emphasize the importance of considering both circuit parameterization and the properties of quantum measurement probabilities when designing quantum classifiers. Several limitations warrant further investigation. Although our Fourier analysis characterizes how additional trainable parameters contribute to Fourier coefficient parameterization, the extent to which individual coefficients can be independently controlled remains an open question. Moreover, the current evaluation is limited to numerical simulations on two image classification benchmarks with dimensionality reduction. Increasing variational depth also introduces additional quantum gates, which may affect classification performance under realistic hardware conditions. Future work will further investigate the relationship between Fourier coefficient controllability and classification performance and evaluate FM-DRU under finite-shot measurements and realistic hardware noise. Extending the framework to higher-dimensional inputs and larger-scale classification tasks is another promising direction for future research.\par\endgroup

\section*{Code Availability}
The source code and experimental configurations for reproducing the results reported in this paper are publicly available at \url{https://github.com/yxSMU/FM-DRU}.

\appendix
\makeatletter
\renewcommand{\@seccntformat}[1]{Appendix~\csname the#1\endcsname.\hskip 0.5em}
\makeatother
\section{Derivation of the Fourier Coefficient Parameterization}
\label{app:fmdru-fourier}

As shown in Eq.~\eqref{eq:fmdru-fourier-expansion}, the measurement expectation value of a data re-uploading quantum circuit admits a finite Fourier expansion in the input data,
\begin{equation}
\label{eq:fmdru-app-output}
f(\boldsymbol{x},\boldsymbol{\theta})
=\sum_{\boldsymbol{\omega}\in\Omega}
c_{\boldsymbol{\omega}}(\boldsymbol{\theta})
e^{i\boldsymbol{\omega}^{\top}\boldsymbol{x}}.
\end{equation}
Here, $c_{\boldsymbol{\omega}}(\boldsymbol{\theta})$ denotes the Fourier coefficient at input frequency $\boldsymbol{\omega}$. To clarify how the trainable rotation parameters contribute to these coefficients, we start with a single variational rotation gate and derive the parameterization of the Fourier coefficients for the full circuit.

\noindent\textbf{Spectral Decomposition of Variational Rotation Gates.}\par
\noindent Consider a quantum circuit with $P$ independent variational rotation parameters, each used in exactly one rotation gate. The $j$th variational rotation gate takes the form
\begin{equation}
\label{eq:fmdru-app-gate}
R_j(\theta_j)=e^{-i\theta_j H_j},
\end{equation}
where $\theta_j$ is the trainable rotation angle and $H_j$ is the Hermitian generator of the gate. The $R_Y$ and $R_Z$ gates used in this work have generators $Y/2$ and $Z/2$, respectively, both with distinct eigenvalues $+1/2$ and $-1/2$.

To separate the trainable parameter from the matrix representation of the rotation gate, we apply the spectral decomposition of $H_j$ to obtain
\begin{equation}
\label{eq:fmdru-app-spectral}
\begin{aligned}
R_j(\theta_j)
&=e^{-i\theta_j/2}\Pi_{j,+}
+e^{i\theta_j/2}\Pi_{j,-}\\
&=\sum_{s_j\in\{+,-\}}
e^{-i\lambda_{s_j}\theta_j}\Pi_{j,s_j},
\end{aligned}
\end{equation}
where $\lambda_+=1/2$, $\lambda_-=-1/2$, and $\Pi_{j,+}$ and $\Pi_{j,-}$ are the projectors onto the corresponding eigenspaces.

Equation~\eqref{eq:fmdru-app-spectral} expresses each rotation gate as the sum of two matrix terms. The trainable parameter $\theta_j$ appears only in the exponential factors, while the projectors are independent of the rotation angle. This separation allows us to make the dependence of the full circuit on all rotation parameters explicit.

\noindent\textbf{Expansion with Respect to Variational Parameters.}\quad
We substitute Eq.~\eqref{eq:fmdru-app-spectral} into the full circuit. Since each variational rotation gate contributes two terms, expanding all $P$ rotations yields at most $2^P$ terms. Each term corresponds to choosing one of the two terms from each rotation gate.

Let $\boldsymbol{s}=(s_1,\ldots,s_P)\in\{+,-\}^{P}$ denote one such choice. Multiplying the exponential factors within each term gives
\begin{equation}
\label{eq:fmdru-app-unitary}
U(\boldsymbol{x},\boldsymbol{\theta})
=\sum_{\boldsymbol{s}\in\{+,-\}^{P}}
A_{\boldsymbol{s}}(\boldsymbol{x})
e^{-i\sum_{j=1}^{P}\lambda_{s_j}\theta_j}.
\end{equation}
For a given $\boldsymbol{s}$, we obtain the matrix $A_{\boldsymbol{s}}(\boldsymbol{x})$ by replacing each variational rotation gate with the selected projector, retaining the data encoding and fixed entangling gates, and multiplying the resulting matrices in the original circuit order.

Each term in Eq.~\eqref{eq:fmdru-app-unitary} thus consists of a matrix $A_{\boldsymbol{s}}(\boldsymbol{x})$ that depends on the input data and an exponential factor that contains the variational rotation parameters.

Now consider the initial quantum state $|\psi_0\rangle$ and the measurement observable $M$. Since the expectation value contains both $U^\dagger$ and $U$, we use $\boldsymbol{s}$ and $\boldsymbol{t}$ to denote the respective eigenvalue choices in their expansions. Substituting Eq.~\eqref{eq:fmdru-app-unitary} into the expectation value gives
\begin{equation}
\label{eq:fmdru-app-expectation}
\begin{aligned}
f(\boldsymbol{x},\boldsymbol{\theta})
&=\langle\psi_0|U^\dagger MU|\psi_0\rangle\\
&=\sum_{\boldsymbol{s},\boldsymbol{t}}
\langle\psi_0|
A_{\boldsymbol{s}}^\dagger(\boldsymbol{x})
M A_{\boldsymbol{t}}(\boldsymbol{x})
|\psi_0\rangle\\
&\quad\times
e^{i\sum_{j=1}^{P}
(\lambda_{s_j}-\lambda_{t_j})\theta_j}.
\end{aligned}
\end{equation}
Taking the Hermitian adjoint of $U$ reverses the sign of the exponent. Thus, when the exponential factors in $U^\dagger$ and $U$ are multiplied, the coefficient of each rotation parameter $\theta_j$ is the difference between two eigenvalues,
\begin{equation}
\label{eq:fmdru-app-difference}
\begin{aligned}
m_j
&=\lambda_{s_j}-\lambda_{t_j}\\
&\in
\left\{
-\frac12-\frac12,\,
\frac12-\frac12,\,
\frac12+\frac12
\right\}\\
&=\{-1,0,1\}.
\end{aligned}
\end{equation}
Each rotation parameter can therefore enter the exponent with a positive or negative sign, or cancel when the two eigenvalues coincide. For example, when $P=2$, the exponential factors can take forms such as $e^{i\theta_1}$, $e^{i(\theta_1+\theta_2)}$, and $e^{i(\theta_1-\theta_2)}$.

Different eigenvalue choices can yield the same differences. Grouping terms by their difference vector $\boldsymbol m=(m_1,\ldots,m_P)$ gives
\begin{equation}
\label{eq:fmdru-app-parameter}
f(\boldsymbol{x},\boldsymbol{\theta})
=\sum_{\boldsymbol m\in\{-1,0,1\}^{P}}
B_{\boldsymbol m}(\boldsymbol{x})
e^{i\boldsymbol m^\top\boldsymbol{\theta}},
\end{equation}
where $B_{\boldsymbol m}(\boldsymbol{x})$ sums the coefficients of terms in Eq.~\eqref{eq:fmdru-app-expectation} with the same exponential factor. After grouping, all variational rotation parameters appear explicitly in the exponents, and $B_{\boldsymbol m}(\boldsymbol{x})$ is independent of these parameters.

\noindent\textbf{Fourier Coefficient Parameterization.}\quad
Equation~\eqref{eq:fmdru-app-parameter} expresses the circuit output as an expansion in the variational rotation parameters. To determine how these parameters affect the Fourier coefficients at different input frequencies, we further expand $B_{\boldsymbol m}(\boldsymbol{x})$ in the input frequencies.

Since $B_{\boldsymbol m}(\boldsymbol{x})$ depends on the input data only through the encoding operations in the original circuit, the same spectral decomposition used to obtain Eq.~\eqref{eq:fmdru-fourier-expansion} gives
\begin{equation}
\label{eq:fmdru-app-input}
B_{\boldsymbol m}(\boldsymbol{x})
=\sum_{\boldsymbol{\omega}\in\Omega}
D_{\boldsymbol{\omega},\boldsymbol m}
e^{i\boldsymbol{\omega}^{\top}\boldsymbol{x}}.
\end{equation}
Here, $D_{\boldsymbol{\omega},\boldsymbol m}\in\mathbb C$ is the coefficient associated with input frequency $\boldsymbol{\omega}$ and rotation parameter combination $\boldsymbol m$. It depends on the circuit architecture, data encoding parameters, initial quantum state, and measurement observable, and is independent of both $\boldsymbol{x}$ and $\boldsymbol{\theta}$.

Substituting Eq.~\eqref{eq:fmdru-app-input} into Eq.~\eqref{eq:fmdru-app-parameter} and interchanging the sums yields
\begin{equation}
\label{eq:fmdru-app-joint}
\begin{aligned}
&f(\boldsymbol{x},\boldsymbol{\theta})\\
&\quad=\sum_{\boldsymbol m}
\sum_{\boldsymbol{\omega}\in\Omega}
D_{\boldsymbol{\omega},\boldsymbol m}
e^{i\boldsymbol{\omega}^{\top}\boldsymbol{x}}
e^{i\boldsymbol m^\top\boldsymbol{\theta}}\\
&\quad=\sum_{\boldsymbol{\omega}\in\Omega}
\underbrace{
\left(
\sum_{\boldsymbol m\in\{-1,0,1\}^{P}}
D_{\boldsymbol{\omega},\boldsymbol m}
e^{i\boldsymbol m^\top\boldsymbol{\theta}}
\right)
}_{c_{\boldsymbol{\omega}}(\boldsymbol{\theta})}
e^{i\boldsymbol{\omega}^{\top}\boldsymbol{x}}.
\end{aligned}
\end{equation}
This rearrangement groups terms with the same input frequency $\boldsymbol{\omega}$. Within each group, the weighted sum over all rotation parameter combinations gives the Fourier coefficient at that frequency. Comparing Eqs.~\eqref{eq:fmdru-app-output} and~\eqref{eq:fmdru-app-joint}, we obtain
\begin{equation}
\label{eq:fmdru-app-coefficient}
\boxed{
c_{\boldsymbol{\omega}}(\boldsymbol{\theta})
=\sum_{\boldsymbol m\in\{-1,0,1\}^{P}}
D_{\boldsymbol{\omega},\boldsymbol m}
e^{i(m_1\theta_1+\cdots+m_P\theta_P)}
}.
\end{equation}
This recovers Eq.~\eqref{eq:fmdru-coefficient} in the main text. The Fourier coefficient at each input frequency thus admits a finite Fourier expansion in the variational rotation parameters. Since each $m_j$ takes one of three values, $P$ independent variational rotation parameters yield $3^P$ candidate combinations. The nonzero coefficients $D_{\boldsymbol{\omega},\boldsymbol m}$ determine which combinations contribute to the Fourier coefficient.

\section[Proof of the Lower Bound on Inter-Class Trace Distance]{Proof of the Lower Bound on Inter-Class Trace Distance}
\label{app:margin}

We prove that if two samples from different classes both meet the prescribed classification margin $m$, the trace distance between their output states is at least $m$. We first relate the classification margin to the measurement probability distributions and then derive the lower bound on the trace distance.

\blockheading{Classification Margin and Measurement Probability Differences.}
Following the notation of Section~\ref{sec:fmdru-margin}, consider inputs $\boldsymbol x_a$ and $\boldsymbol x_b$ from classes $a$ and $b$, respectively, with $a\neq b$. If both samples satisfy the margin requirement, Eq.~\eqref{eq:margin-pair} gives
\begin{equation}
\label{eq:margin-b-pair}
\begin{aligned}
p_a(\boldsymbol x_a)-p_b(\boldsymbol x_a)&\geq m,\\
p_b(\boldsymbol x_b)-p_a(\boldsymbol x_b)&\geq m.
\end{aligned}
\end{equation}
Each inequality in Eq.~\eqref{eq:margin-b-pair} compares the probabilities of two classes for a single sample. To compare the two samples for the same class, we add the inequalities and regroup the terms by class,
\begin{equation}
\label{eq:margin-b-sum}
\begin{aligned}
&\left[p_a(\boldsymbol x_a)-p_a(\boldsymbol x_b)\right]\\
&\quad+\left[p_b(\boldsymbol x_b)-p_b(\boldsymbol x_a)\right]\geq 2m.
\end{aligned}
\end{equation}
The first term compares the probabilities of measuring $|a\rangle$ for the two samples, and the second compares the probabilities of measuring $|b\rangle$. This directly relates the classification margin to differences in measurement probabilities across samples.

\blockheading{Distance Between Measurement Probability Distributions.}
To compare the two samples over the entire computational basis, we collect the probabilities of all $2^n$ outcomes in the vector
\[
\boldsymbol p(\boldsymbol x)=
\left(p_0(\boldsymbol x),\ldots,p_{2^n-1}(\boldsymbol x)\right)^\top.
\]
We quantify the difference between the two distributions using the total variation distance,
\begin{equation}
\label{eq:margin-b-tv}
\begin{aligned}
&D_{\mathrm{TV}}\big(\boldsymbol p(\boldsymbol x_a),\boldsymbol p(\boldsymbol x_b)\big)\\
&\qquad=\frac12\sum_{k=0}^{2^n-1}
\left|p_k(\boldsymbol x_a)-p_k(\boldsymbol x_b)\right|.
\end{aligned}
\end{equation}
Equation~\eqref{eq:margin-b-tv} sums the absolute probability differences over all computational basis states and divides the result by two. Since each summand is nonnegative, retaining only the terms for $|a\rangle$ and $|b\rangle$ in Eq.~\eqref{eq:margin-b-sum} gives the lower bound
\begin{equation}
\label{eq:margin-b-two}
\begin{aligned}
&D_{\mathrm{TV}}\big(\boldsymbol p(\boldsymbol x_a),\boldsymbol p(\boldsymbol x_b)\big)\\
&\quad\geq\frac12\Big(
|p_a(\boldsymbol x_a)-p_a(\boldsymbol x_b)|\\
&\qquad\qquad+|p_b(\boldsymbol x_b)-p_b(\boldsymbol x_a)|\Big).
\end{aligned}
\end{equation}
Applying $|z|\geq z$ for $z\in\mathbb R$ and using Eq.~\eqref{eq:margin-b-sum}, we obtain
\begin{equation}
\label{eq:margin-b-lower}
\begin{aligned}
&D_{\mathrm{TV}}\big(\boldsymbol p(\boldsymbol x_a),\boldsymbol p(\boldsymbol x_b)\big)\\
&\quad\geq\frac12\Big[
p_a(\boldsymbol x_a)-p_a(\boldsymbol x_b)\\
&\qquad\qquad+p_b(\boldsymbol x_b)-p_b(\boldsymbol x_a)\Big]\\
&\quad\geq\frac12\times 2m\\
&\quad=m.
\end{aligned}
\end{equation}
Thus, if both samples from distinct classes meet the prescribed margin, the total variation distance between their computational basis measurement distributions is at least $m$.

\blockheading{Trace Distance Between Output Quantum States.}
The preceding result quantifies how well a computational basis measurement distinguishes the two output states. To quantify the distinguishability of the states themselves, we use the trace distance
\begin{equation}
\label{eq:margin-b-trace}
D_{\mathrm{tr}}(\rho_a,\rho_b)=\frac12\|\rho_a-\rho_b\|_1,
\end{equation}
where $\rho_a$ and $\rho_b$ are the density matrices of the output states for $\boldsymbol x_a$ and $\boldsymbol x_b$, respectively, and $\|\cdot\|_1$ denotes the trace norm. By the measurement characterization of trace distance, the trace distance between two quantum states equals the maximum total variation distance between the classical outcome distributions over all possible quantum measurements. Since measurement in the computational basis is one such measurement,
\begin{equation}
\label{eq:margin-b-measurement}
D_{\mathrm{tr}}(\rho_a,\rho_b)
\geq D_{\mathrm{TV}}\big(\boldsymbol p(\boldsymbol x_a),\boldsymbol p(\boldsymbol x_b)\big).
\end{equation}
Combining Eqs.~\eqref{eq:margin-b-lower} and~\eqref{eq:margin-b-measurement} yields
\begin{equation}
\label{eq:margin-b-result}
D_{\mathrm{tr}}(\rho_a,\rho_b)\geq m.
\end{equation}
This completes the proof.

\setlength{\bibsep}{5.22pt}
\apptocmd{\thebibliography}{
  \rightskip=0pt plus 7em\relax
  \interlinepenalty=10000\relax}{}{\errmessage{Bibliography hook failed}}
\newcommand{\DOIprefix}{}
\newcommand{\doi}[1]{\mbox{\href{https://doi.org/#1}{doi:\nolinkurl{#1}}}}
\bibliographystyle{cas-model2-names}
\bibliography{references}

\end{document}